\pdfoutput=1
\documentclass[12pt]{article}
\usepackage[margin=1in]{geometry}
\usepackage{amsmath,amssymb,amsfonts}
\usepackage{graphicx}
\usepackage{tikz}
\usetikzlibrary{decorations.pathreplacing}
\usetikzlibrary{arrows.meta}
\usepackage{pgfplots}
\pgfplotsset{compat=1.16}
\usepgfplotslibrary{groupplots}
\usepgfplotslibrary{fillbetween}
\usetikzlibrary{calc}
\usepackage[hidelinks]{hyperref}
\usepackage{booktabs}
\usepackage{array}
\usepackage{caption}
\usepackage{float}
\usepackage{enumitem}
\usepackage{authblk}
\usepackage{indentfirst}
\usepackage[T1]{fontenc}
\usepackage{placeins}
\usepackage{xcolor}
\hypersetup{
  pdftitle={Feasibility of Global Neutrino Beam Communication},
  pdfauthor={Joseph Lau, Jay Hauser}
}

\definecolor{UCLAGold}{HTML}{FFD100}
\definecolor{UCLADarkBlue}{HTML}{003B5C}
\definecolor{AccentRed}{HTML}{D55E00}

\title{\Large\bfseries Feasibility of Global Neutrino Beam Communication}
\author{Joseph Lau}
\author{Jay Hauser}
\affil{Department of Physics and Astronomy,\\
University of California,\\
Los Angeles, CA 90095, USA}

\date{}

\begin{document}

\maketitle

\begin{abstract}
We present a unified framework for evaluating the feasibility of global communication via neutrinos produced by two different sources.  The more conventional source of neutrinos is pion decay in a charged pion beamline.  The less conventional source of neutrinos is the decay of muons that have been cooled and bunched within a muon storage ring, which can be envisaged as an intermediate stage in the development of a muon collider.
The accelerator and interaction physics that determine data transmission, such as beam divergence, muon range, and Cherenkov detection threshold, are explicitly laid out, and a rate scaling law linking source parameters to the detected signal rate is derived. The resulting detected event rates are compared across source types and to previous estimates. The pulse-position modulation channel capacity formula is generalized to arbitrary frame size, and the power and energy per bit are estimated for each scenario. The framework is applied to recent operational and near-future pion-decay beamline experiments alongside a cooled-muon benchmark. 
These considerations show that cooled-muon-decay neutrino beams can provide 1 to 100 bit/s communication directly through the Earth, which is 3 to 5 orders of magnitude higher than the rate provided by pion-decay neutrino beams.
\end{abstract}

\tableofcontents

\newpage

\section{Introduction}

Neutrino beams have long been proposed as a way to send information through dense media and over intercontinental baselines.  The neutrino's extremely weak interactions allow such beams to pass through the Earth unimpeded, along a straight-line path up to the full diameter $L_{\max}=12,756$~km, but also make them extremely hard to detect. 

For pion-decay beamlines, referred to throughout as neutrino beam-pion decay (NB-PD) sources, Saenz et al. proposed, in 1977, collimated accelerator neutrino beams of 1 to 100 GeV for telecommunication over global distances~\cite{saenz1977}. In 1979, Subotowicz computed the neutrino flux from accelerator pion and kaon decay at 10 to 1000 light-years and concluded that background, detector size and detection efficiency limit such interstellar links, while global links of $10^3$ to $10^4$ km through the Earth avoid these difficulties~\cite{subotowicz1979}. 
In 2010, Huber estimated that the MINOS beam, then one of the most intense neutrino beams, would need an improvement of at least 6 orders of magnitude for submarine communication~\cite{huber}. A 2012 demonstration with the NuMI beam and the MINERvA detector reached 0.1 bit/s with a 1\% bit error rate over $1.035$~km~\cite{stancil}. More recently, Geitz et al.~\cite{geitz2025} argued that existing proton beams of 120 to 400 GeV and a stationary detector of extremely large $10^9$~m$^3$ volume, 
would support a feasible link, exchanging a 256-bit key in about 2.5s at a 100~Hz pulse rate, or about 100~bit/s.

Neutrinos produced by the decay of muons that have been cooled and bunched within a muon storage ring are referred to throughout as neutrino beam-cooled muon (NB-CM) sources. Such a storage ring, supplied by an intense muon source could produce highly collimated neutrino beams, potentially intense enough for hundreds of charged-current interactions per year in a detector on the far side of the Earth~\cite{geer}. This can be envisaged as an intermediate stage in the development of a muon collider~\cite{muoncollider2023}, as it does not require nearly as much cooling and acceleration as would be needed for the final machine. 
Silagadze put forward muon collider neutrino beams for interstellar communication and estimated that a multi-TeV collider at several light-years, with its beam directed at the Earth, would be detectable after a 1-year run of an IceCube-type telescope~\cite{silagadze2008}. Huber applied a 150 GeV muon storage ring to one-way communication with submerged submarines, finding about 10~bit/s at a $10^4$~km baseline and 1 to 100 bit/s across the oceans, depending on location and detection mode~\cite{huber}. 

The goal of this paper is to reconcile these conclusions by providing a unified framework that evaluates both source types under the same assumptions while specifying the requirements for a feasibility region where neutrino beams genuinely become competitive as a communication technology.

All of these scenarios rely on the same underlying decay chains to produce high-energy neutrinos. A high-power proton beam hits a target, producing charged pions that decay predominantly via:
\begin{equation}
\pi^+ \to \mu^+ + \nu_\mu, \qquad \pi^- \to \mu^- + \bar{\nu}_\mu
\end{equation}
For an NB-PD source, this is the process: the focused pions decay into a conventional neutrino beam. However, for NB-CM sources, the resulting muons then decay through:
\begin{equation}
\mu^- \to e^- + \bar{\nu}_e + \nu_\mu, \qquad \mu^+ \to e^+ + \nu_e + \bar{\nu}_\mu
\label{eq:muon_decay}
\end{equation}
in the long straight sections of the ring, which create the intense, tightly collimated neutrino beams. The beam contains both neutrinos and antineutrinos, but since $\sigma_{CC}^{\bar\nu} \simeq \frac{1}{2}\sigma_{CC}^{\nu}$ (Eqn~\ref{eq:sigma_cc}), we treat it as an effective $\nu_\mu$ flux throughout (see \S2.3). Our criterion for feasible communication is the ability to reach a channel capacity in the range $C \sim 1$--$100$~bit/s. Pulse-position modulation (PPM~\cite{pierce1978}) is the primary method for encoding data used in this paper (see \S3).

\section{Source and Detection Physics}

\subsection{NB-PD Sources}

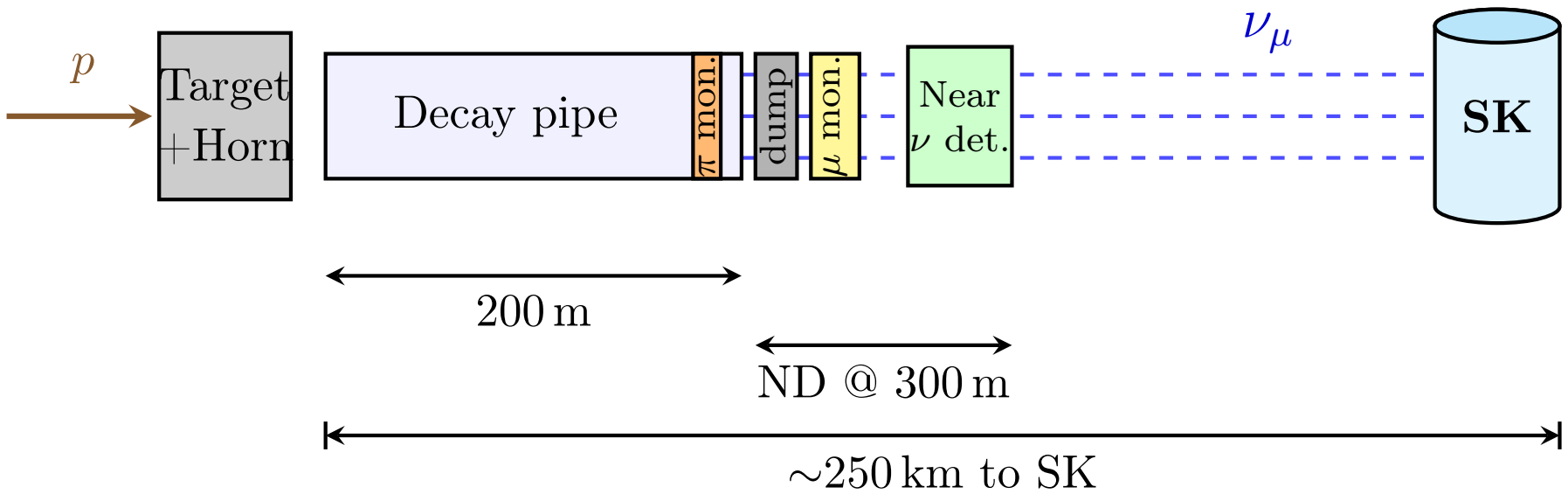
\begin{figure}[H]
\centering
\begin{tikzpicture}[every node/.style={font=\small}, >=stealth, scale=1.05]
  \foreach \y in {0.30, 0.60, 0.90} {
    \draw[blue!70, thick, dashed] (4.2,\y) -- (9.2,\y);
  }
  \node[blue!80!black, font=\normalsize] at (8.0,1.20) {$\nu_\mu$};

  \draw[->, very thick, brown!70!black] (-1.1,0.6) -- (-0.05,0.6);
  \node[brown!70!black, above, font=\footnotesize] at (-0.55,0.7) {$p$};

  \fill[gray!40] (0,0) rectangle (0.95,1.2);
  \draw[thick] (0,0) rectangle (0.95,1.2);
  \node[align=center, font=\footnotesize] at (0.475,0.6) {Target\\[1pt]+Horn};

  \draw[thick, fill=blue!6] (1.2,0.15) rectangle (4.2,1.05);
  \node[font=\footnotesize] at (2.5,0.6) {Decay pipe};

  \fill[orange!55] (3.85,0.15) rectangle (4.05,1.05);
  \draw[thick] (3.85,0.15) rectangle (4.05,1.05);
  \node[font=\scriptsize, rotate=90] at (3.95,0.60) {$\pi$ mon.};

  \fill[gray!60] (4.30,0.15) rectangle (4.60,1.05);
  \draw[thick] (4.30,0.15) rectangle (4.60,1.05);
  \node[font=\scriptsize, rotate=90] at (4.45,0.60) {dump};

  \fill[yellow!50] (4.70,0.15) rectangle (5.05,1.05);
  \draw[thick] (4.70,0.15) rectangle (5.05,1.05);
  \node[font=\scriptsize, rotate=90] at (4.875,0.60) {$\mu$ mon.};

  \fill[green!20] (5.40,0.10) rectangle (6.15,1.10);
  \draw[thick] (5.40,0.10) rectangle (6.15,1.10);
  \node[align=center, font=\scriptsize] at (5.775,0.60) {Near\\$\nu$ det.};

  \draw[thick, fill=cyan!12] (9.20,-0.05) -- (9.20,1.25) arc (180:0:0.45 and 0.12) -- (10.10,-0.05) arc (0:-180:0.45 and 0.12);
  \draw[thick, fill=cyan!25] (9.65,1.25) ellipse (0.45 and 0.12);
  \node[font=\footnotesize\bfseries] at (9.65,0.60) {SK};

  \draw[<->, thick] (1.2,-0.55) -- node[below, font=\footnotesize] {200\,m} (4.2,-0.55);
  \draw[<->, thick] (4.30,-1.05) -- node[below, font=\footnotesize] {ND @ 300\,m} (6.15,-1.05);
  \draw[<->, thick] (1.2,-1.70) -- node[below, font=\footnotesize] {${\sim}250$\,km to SK} (10.10,-1.70);
  \draw[thick] (1.2,-1.60) -- (1.2,-1.80);
  \draw[thick] (10.10,-1.60) -- (10.10,-1.80);
\end{tikzpicture}
\caption{Schematic of the K2K (KEK-to-Kamioka) NB-PD source~\cite{k2k}. Protons strike the target and magnetic horn, producing focused $\pi^+$ that decay into $\nu_\mu$ along the 200\,m decay pipe. A $\pi$ monitor near the end of the pipe records the pion spectrum, a beam dump absorbs surviving hadrons, and a downstream $\mu$ monitor measures the on-axis muon flux that cross-calibrates the neutrino yield. The near $\nu$ detector at 300\,m samples the beam before it propagates ${\sim}250$\,km through the Earth to the Super-Kamiokande (SK) water Cherenkov far detector.}
\label{fig:k2k_layout}
\end{figure}

Conventional NB-PD sources use a high-energy proton beam to produce pions that are focused by magnetic horns ($B_\phi(r) \propto I/r$) before decaying into neutrinos. The horns select one charge sign, increasing the on-axis flux by ${\sim}20\times$ (K2K, 2 horns, 250~kA)~\cite{k2k}. These sources offer a technologically conservative alternative to an NB-CM source, since proton drivers and magnetic horns already exist. The central question is how far present beam powers and energies can be pushed to maximize the detected rate. A representative NB-PD beamline is shown in Fig.~\ref{fig:k2k_layout}.

Facilities such as MINOS~\cite{minos}, K2K, T2K~\cite{t2k}, NOvA~\cite{nova}, DUNE~\cite{dune_tdr} and Hyper-K~\cite{hyperk} all belong to this NB-PD class. The beam divergence angle $\theta_0 = p_T/p_L$, where $p_T$ is transverse momentum and $p_L$ longitudinal momentum, controls the on-axis flux. With $p_T = 0.5$~GeV fixed by magnetic horn focusing and $p_L = 50$~GeV, $\theta_0 \sim 10$~mrad. Doubling $p_L$ to 100~GeV tightens the beam to $\theta_0 \sim 5$~mrad, so a higher $p_L$ and stronger horn focusing together drive the on-axis flux, and the resulting detected rate and capacity. 

\subsection{NB-CM Sources}

The NB-CM class covers any source of cooled, stored muons, with the muon collider front end as the leading example. In a muon collider, intense beams of $\mu^+\mu^-$ collide head-on at center-of-mass energies up to the multi-TeV scale. The muon rest lifetime $\tau_\mu \approx 2.2$~$\mu$s is dilated to $\tau_\mu' = \gamma\tau_\mu = (E_0/m_\mu)\tau_\mu$ at high energy $E_0$, allowing muons to circulate for many turns:
\begin{equation}
N(s) = N_0 \exp\left[-\frac{s}{\beta\gamma c\tau_\mu}\right]
\end{equation}
where $s$ is the path length and $N_0$ is the initial population. The large muon mass ($m_\mu \simeq 207\,m_e$) suppresses synchrotron radiation by ${\sim}9$ orders of magnitude relative to electrons, enabling high luminosities in compact rings. The muons are produced from pion decay, captured, cooled in six-dimensional phase space, and rapidly accelerated before they decay. Their decays generate intense secondary neutrino radiation.

The NB-CM is the first stage of this muon collider chain. A high-power proton driver creates a pion shower, and the resulting muons are captured, bunched, cooled, and accelerated to stored energies $E_0$ in the 10--50~GeV range. The muons circulate in a storage ring whose long straight sections are aimed at far detectors, with a fraction $f_\text{straight} \simeq L_\text{straight} / C_\text{ring}$~\cite{geer} decaying toward the detector. Note that the circumference itself does not enter the rate. A stored muon decays uniformly
along its path, so the fraction of its decays in the production straight is $f_\text{straight}$ regardless of the ring size, given that the ring holds the muons until they decay. Only $f_\text{straight}$ is adjustable and bounded, since a racetrack carries two straights and geometry caps it at $0.5$. The IDS-NF racetrack lattice already reaches $0.37$ using superconducting arcs to shorten the bends~\cite{ids_nf,idr}, so the margin left is a factor $1.3$ in $S$, which an $8\%$ rise in $E_0$ matches on its own. Decay in the straight section of such a ring ~\cite{johnstone} produces an intense, narrowly collimated neutrino beam with a well-known energy spectrum. The beam divergence angle is $\theta_0 = m_\mu/E_0$, giving $\theta_0 \sim 0.70$~mrad for $E_0 = 150$~GeV. This $\theta_0 = 1/\gamma$ is the ultra-relativistic beaming half-angle, a characteristic scale over which the flux falls, valid for $\gamma \gg 1$ across the 25 to 150~GeV band ($\gamma = 240$ to $1400$). The hardest neutrinos, up to the endpoint $E_0$, occupy a tighter forward core. It presumes the stored-muon divergence is cooled below $1/\gamma$~\cite{papadopoulos}, and it is specific to muon decay, whereas the NB-PD divergence comes from the horn focusing. The illuminated area $A = (L\theta_0)^2$ at a baseline $L \sim 10^4$~km is ${\sim}200\times$ smaller than for an NB-PD source with the ${\sim}10$~mrad ($0.6^\circ$) divergence of the NB-PD beams in Table~\ref{tab:master}, since $(0.7/10)^2 \approx 1/200$, concentrating the neutrino flux into a much tighter spot. Beam divergence alone does not fully explain the rate difference. It must be combined with the storage-ring geometry and higher muon energies discussed below.

\begin{figure}[H]
\centering
\begin{tikzpicture}[
    >=stealth,
    stage/.style={draw, thick, minimum width=1.35cm, minimum height=0.95cm,
                  align=center, font=\scriptsize, rounded corners=1.5pt},
    arr/.style={->, thick, shorten >=2pt, shorten <=2pt}
  ]
  \node[stage, fill=brown!30]  (proton) at (0,0)    {Proton\\driver};
  \node[stage, fill=gray!40]   (tgt)    at (1.7,0)  {Target\\+ capture};
  \node[stage, fill=blue!12]   (dec)    at (3.4,0)  {$\pi{\to}\mu$ decay\\+ rotator};
  \node[stage, fill=green!20]  (cool)   at (5.1,0)  {6D\\cooling};
  \node[stage, fill=yellow!35] (linac)  at (6.8,0)  {Linac\\0.9\,GeV};
  \node[stage, fill=yellow!55] (rla)    at (8.5,0)  {RLA\\12.6\,GeV};
  \node[stage, fill=orange!50] (ffag)   at (10.2,0) {FFAG\\25\,GeV};

  \draw[arr] (proton) -- (tgt);
  \draw[arr] (tgt)    -- (dec);
  \draw[arr] (dec)    -- (cool);
  \draw[arr] (cool)   -- (linac);
  \draw[arr] (linac)  -- (rla);
  \draw[arr] (rla)    -- (ffag);

  \draw[line width=1.6pt, -{Stealth[length=6pt,width=5pt]}] (ffag.east) -- (11.33,0)
    node[midway, above, font=\tiny] {$\mu$};

  \draw[line width=1.4pt, blue!55!black] (11.90, 0.45) -- (13.20, 0.45);
  \draw[line width=1.4pt, blue!55!black] (11.90,-0.45) -- (13.20,-0.45);
  \draw[line width=1.4pt, blue!55!black] (11.90, 0.45) arc (90:270:0.45);
  \draw[line width=1.4pt, blue!55!black] (13.20,-0.45) arc (-90:90:0.45);

  \node[font=\tiny, align=center] at (12.55, 0) {Decay\\ring};

  \node[font=\tiny, align=center] (sslab) at (12.55, 1.05) {Straight section};
  \draw[->, thin, shorten >=1.5pt] (sslab.south) -- (12.55, 0.49);

  \draw[line width=2.4pt, blue!70!black, -{Stealth[length=6pt,width=6pt]}]
    (13.80, 0.45) -- (14.45, 0.45);
  \node[font=\small, blue!70!black] at (14.12, 0.80) {$\nu_\mu$};
  \node[font=\tiny, align=left, anchor=west] at (14.50, 0.45) {To far\\detector};

\end{tikzpicture}
\caption{Schematic of an IDS-NF-style NB-CM accelerator chain~\cite{ids_nf_ipac}. A multi-MW proton driver strikes a target to produce pions, which are captured and phase-rotated into a muon bunch. The muons are cooled in six-dimensional phase space and accelerated to a stored energy $E_0 = 25$~GeV. They are injected into a racetrack decay ring whose long straight section is aimed at the far detector, and muon decays along that straight produce the tightly collimated $\nu_\mu$ beam used for communication.}
\label{fig:ids_nf_layout}
\end{figure}
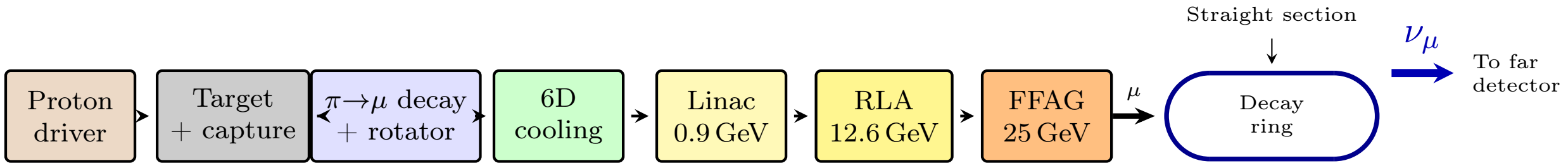

In both cases, the neutrino source is muon decay in flight (Eqn~\ref{eq:muon_decay}). The collider repurposes circulating beams to produce forward-decay neutrinos, while the NB-CM is purpose-built to point at a detector, with less strict requirements on cooling ($>\mathcal{O}(10^4)$ reduction in phase space volume for the collider)~\cite{cooling,muoncollider2023,imcc2021,boscolo2019}. The full IDS-NF accelerator complex~\cite{ids_nf_ipac} is shown in Fig.~\ref{fig:ids_nf_layout}.

For unpolarized muons of energy $E_0 = \gamma m_\mu$, the on-axis $\nu_\mu$ flux $\phi$ from a straight section with $N_\mu$ decays at distance $L$ from the storage ring is:
\begin{equation}
\frac{d\phi}{dE_\nu} = \frac{2\,E_0\,N_\mu}{m_\mu^6\,\pi\,L^2}\,(1-\beta)\,E_\nu^2\left[3\,m_\mu^2 - 4\,E_0\,E_\nu\,(1-\beta)\right]
\label{eq:onaxis_flux}
\end{equation}
with $\beta = \sqrt{1 - m_\mu^2/E_0^2}$ and beam divergence $\theta_0 = m_\mu / E_0 \sim \gamma^{-1}$~\cite{huber}, collimating neutrinos into a forward cone of half-angle $\theta_0$. The secondary muon flux is:
\begin{equation}
\phi_\mu = \frac{10^6\,\rho\,N_A}{2}\int_0^{E_0}dE_\nu\int_{E_-}^{E_\nu}dE_\mu\;\frac{d\phi}{dE_\nu}\,\frac{d\sigma}{dE_\mu}\,R_\mu
\label{eq:muon_flux}
\end{equation}
where $\rho$ is the medium density, $N_A$ is Avogadro's number, $\sigma_{CC}$ is the CC cross section (Eqn~\ref{eq:sigma_cc}), and $E_- = \max\{E_\theta, E_\text{min}\}$ with $E_\theta = E_\nu / (1 + 2E_\nu\theta_\nu^2)$~\cite{huber}. The $\phi_\mu \propto E_0^4$ scaling is what drives the rate analysis that follows.

\subsection{Charged-Current Interactions and Cherenkov Light for Detection}

Muon detection in non-vacuum media relies on Cherenkov light. A charged-current interaction $\nu_\mu + N \to \mu^- + X$ (inclusive scattering~\cite{formaggio_zeller}) produces a relativistic muon that emits Cherenkov radiation when $v_\mu > c/n$~\cite{cherenkov}, with cone angle $\cos(\theta_C) = 1/(n\beta_\mu)$. Cherenkov emission is generic to any transparent dielectric with $n>1$. In this paper, water and ice are used as the medium due to their density, abundant natural availability, and optical clarity at the cubic-kilometer scale. The photon yield per unit path length $x$ over the wavelength band $[\lambda_1, \lambda_2]$ follows the Frank-Tamm formula~\cite{franktamm}:
\begin{equation}
\frac{dN_\gamma}{dx} = 2\pi\alpha\left(1 - \frac{1}{n^2\beta_\mu^2}\right)\left(\frac{1}{\lambda_1} - \frac{1}{\lambda_2}\right)
\end{equation}

For a photon detector of area $a$ at distance $r$ from the track, the expected number of photons are:
\begin{equation}
N_\gamma(r) = \epsilon_q\;a\;\frac{\sin\theta_C}{2\pi r}\;e^{-r/\lambda_\text{abs}}\;\frac{dN_\gamma}{dx}
\end{equation}
where $\lambda_\text{abs}$ is the optical absorption length and $\epsilon_q$ is the sensor quantum efficiency. Requiring $N_\gamma(r_t) \geq N_t$ (the sensor threshold) defines a maximum track distance $r_t$ and effective muon detection area $A_\mu = \pi r_t^2$. The total photon detection area is $A_P = aQ$ for $Q$ detectors, with $a < c^2\Delta t^2\pi$~\cite{huber}.

\begin{equation}
\sigma_{CC}^{\nu N}(E_\nu) \simeq \left(0.67 \times 10^{-38}\;\text{cm}^2\right)\frac{E_\nu}{\text{GeV}}, \qquad \sigma_{CC}^{\bar{\nu}N} \simeq \frac{1}{2}\;\sigma_{CC}^{\nu N}
\label{eq:sigma_cc}
\end{equation}

The inclusive CC cross section in the 10--150~GeV band is well approximated by the linear law in Eqn~\ref{eq:sigma_cc}~\cite{formaggio_zeller}. With $\sigma_{CC} \sim \mathcal{O}(10^{-38})$~cm$^2$, the mean free path in water is $\ell_W \sim 1/(\sigma_{CC}\,n_N) \approx 10^8$--$10^9$~km for $E_\nu \sim 10$~GeV. This minuscule cross section necessitates a large effective detection area and long muon ranges to achieve usable event rates. The $A_\text{eff} \sim 10^3$--$10^4$ m$^2$ used throughout this paper is consistent with present generation in-water Cherenkov instrumented volumes such as KM3NeT and the proposed IceCube-Gen2 extension~\cite{icecube_gen2,km3net}. At the sub-GeV to few-GeV energies of the NB-PD beams, the 20~kton JUNO detector, in operation since 2025, reconstructs atmospheric $\nu_\mu$ tracks with ${\sim}1^\circ$ angular resolution over a ${\sim}10^3$~m$^2$ cross section~\cite{juno}, so the effective area and directional reconstruction assumed here are already realized by an operational experiment at these energies. A longer track crosses more sensors, so the muon range determines whether its direction can be reconstructed. The NB-PD secondary muons range only $2$ to $10$~m in water (Table~\ref{tab:master}), shorter than the sensor spacing of a cubic-kilometer array, while the NB-CM muon travels ${\sim}100$~m and crosses several modules. The $A_\text{eff} \sim 10^3$ to $10^4$~m$^2$ used throughout is a reconstruction area, fixed by the maximum track distance $r_t$, and is well below the $10^6$~m$^2$ geometric cross section of a km-scale array. More generally, the detected rate scales with the product of the neutrino flux and the cross section $\sigma_{CC}$, so gains in detector efficiency, whether from more sensitive photosensors, a lower threshold, or denser instrumentation, will improve reconstruction without shrinking the required detector size. This effective area is a strict lower bound imposed by the small $\sigma_{CC}$, independent of detector efficiency, and is reached with a sparse photomultiplier array strung through natural water or ice, which is the cubic-kilometer technique of IceCube and KM3NeT. Detection requires an instrumented mass on the beam axis, and the deployment depends on the receiver. A stationary receiver, such as a coastal or ground station, uses a fixed large-volume telescope of the KM3NeT or IceCube-Gen2 type. A mobile receiver, such as a submarine, carries a much smaller hull-mounted detector that registers the muon in the seawater around the vessel. The muon range makes this carried detector viable: a secondary muon travels roughly 100~m at these energies and can be produced well outside the instrumented volume, so the effective area is fixed by $R_\mu$ together with the carried volume and exceeds the geometric size of the hull. This range, which also enlarges $A_\text{eff}$ in a fixed telescope, allows a hull-scale detector of order $10^3$~m$^2$ to collect muons produced in the surrounding water, enough to reach the rates shown here. A physical $A_\text{eff}$ would increase with $E_\mu$ through the extra Frank-Tamm photons over a longer track, which only widens the NB-CM to NB-PD ratio. Muons from inclusive CC scattering produce clean Cherenkov tracks, easily distinguishable from neutral current backgrounds. As seen in Eqn~\ref{eq:sigma_cc}, a stored $\mu^-$ makes the signal $\nu_\mu$ at the full $\sigma_{CC}$, while a stored $\mu^+$ makes $\bar\nu_\mu$ at $\tfrac12\sigma_{CC}$, so $\mu^-$ storage is the stronger source choice. Muon decay also produces an equal flux of $\bar\nu_e$ (or $\nu_e$ for $\mu^+$ storage), but the charged-current interaction of the electron-flavor neutrino produces an electromagnetic shower instead of a long muon track. The shower deposits its energy within a few radiation lengths in water (${\sim}5$~m at 25~GeV, compared to a muon range of ${\sim}100$~m at the same energy), giving an effective path length roughly twenty times shorter. Since the detected rate scales with this path length, and a compact shower reconstructs direction much less precisely than a track, the electron-flavor contribution is a small correction with no effect on the feasibility conclusions of this paper.

CC interactions relate the muon and neutrino energies by $E_\mu = (1-y)E_\nu$, with inelasticity $\langle y\rangle \sim 0.4$--$0.6$. The secondary-muon integral (Eqn~\ref{eq:muon_flux}) carries the full $y$-distribution, so the benchmark rate does not depend on a single $\langle y\rangle$. The fixed $\langle y\rangle \approx 0.5$ used for the energy chains is a representative average, and the true $\langle y\rangle$ is lower for $\bar\nu$ and decreases with energy. The muon range $R_\mu$ in a medium follows $dE/dx \simeq a + bE$ (PDG's CSDA), giving:
\begin{equation}
R_\mu(E_\mu) \approx \frac{1}{b\rho}\ln\!\left(1 + \frac{b}{a}\,E_\mu\right)
\end{equation}
where $a$, $b$ are ionization and radiative stopping power coefficients, and $\rho$ is the medium density. The range is nearly linear ($R_\mu \propto E_\mu$) over tens of GeV, with $R_\mu \sim (14.5 + 3.4\,E_\mu/\text{GeV})$~m. Beyond ${\sim}150$~GeV, stochastic radiative losses dominate~\cite{groom}. This linear form is a high-energy asymptote ($E_\mu \gtrsim 10$ to 20~GeV), so the sub-GeV to few-GeV NB-PD secondary muons obtain their $R_\mu$ directly from the CSDA range at their own energies. A longer range increases the chance of passing near a sensor above the $N_t$ threshold, so the detection probability scales as $P_\text{det} \propto R_\mu \propto E_\nu$ in the linear regime. Above ${\sim}150$~GeV of secondary-muon energy, the proportionality flattens as $R_\mu$ turns logarithmic once radiative losses dominate.

Track reconstruction is critical for signal decoding and background rejection. A valid secondary muon track must point back toward the transmitter within angle $\theta_\nu$, yielding a kinematic lower bound energy $E_\theta$. Once the interaction time $t_\mu$ is determined, the event is assigned to a pulse-position
modulation (PPM) slot $j = \lfloor t_\mu / \Delta t \rfloor$, where $\Delta t$ is the slot width and $M$ the number of slots per frame, so each detected event carries up to $\log_2 M$ bits, developed in \S3.

At the signal level, neutrino communication registers individual charged-current events and reads out their arrival times and rate. The usable factors are per-event quantities such as timing, intensity, energy spectrum, flavor, and direction, so the beam has no macroscopic coherent field whose phase or amplitude a transmitter could modulate the way a radio or optical carrier does. This is ideal since PPM encodes the message in event arrival times, without needing coherent wavefronts maintained over the baseline.

\subsection{Detected Muon Rate Scaling}

The detected CC muon rate $S$ combines the flux, cross section, and range factors above:
\begin{equation}
S = \int \sigma_{CC}(E_\nu)\;P_\text{det}(E_\nu)\;\frac{d\phi_\nu}{dE_\nu}\;dE_\nu
\end{equation}

In the GeV-regime of interest and assuming on-axis flux, a simpler, compact scaling form of $S$ can be found. Using the relations above:
\begin{align}
\sigma_{CC}(E_\nu) &\propto E_\nu \notag\\
P_\text{det}(E_\nu) &\propto R_\mu(E_\mu) \propto E_\mu \propto E_\nu \notag\\
\frac{d\phi_\nu}{dE_\nu} &\propto \frac{N_\mu}{L^2}\,\gamma^2\,\frac{1}{E_0}\,f\!\left(\frac{E_\nu}{E_0}\right), \qquad \gamma = \frac{E_0}{m_\mu}
\end{align}
the revised scaling form of the secondary muon rate $S$ is:
\begin{equation}
S \propto \frac{N_\mu}{L^2}\,\gamma^2\,E_0^2 \propto \frac{N_\mu}{L^2}\,\frac{E_0^4}{m_\mu^2}
\end{equation}
and including the fraction of the ring in straight sections, $f_\text{straight}$, and the effective muon detection area $A_\text{eff} = \pi r_t^2$ that implements the Cherenkov threshold, this can be summarized in the compact scaling form for an NB-CM source:
\begin{equation}
S_{\mathrm{NB\text{-}CM}} \propto N_\mu\;\frac{E_0^4}{L^2}\;f_\text{straight}\;A_\text{eff}
\label{eq:nbcm_rate}
\end{equation}
with $N_\mu$ as the number of source muons. Each increase in $E_0$ multiplies the rate steeply: collimation ($E_0^2$) $\times$ CC interaction ($E_0^1$) $\times$ range ($E_0^1$) yields $E_0^4$ total, while $N_\mu$ scales linearly.

For NB-PD sources, the detection physics is identical ($\sigma_{CC} \propto E_\nu$, $P_\text{det} \propto E_\nu$, combined $E_\nu^2$), but the flux differs. Pions make a single pass through a decay tunnel with magnetic horns, so no $\gamma^2$ enhancement or straight-section factor exists. The on-axis flux is $\frac{d\phi}{dE_\nu} \propto \frac{N_p}{L^2}\,f_\text{horn}(E_\nu)$, where $N_p$ is the number of protons on target and $f_\text{horn}$ is the forward-cone fraction, with the underlying pion yields per proton on target constrained by hadron-production measurements~\cite{bmpt,na61_shine}. The magnetic horn fixes this forward-cone acceptance independent of energy, so $f_\text{horn}$ absorbs the forward-cone enhancement in place of a $\gamma^2$ factor. Raising $E_\nu$ at a given beam energy requires higher-energy pions, and the target produces far fewer of them~\cite{bmpt,na61_shine}. The loss in yield offsets the $1/\theta_0^2$ gain in collimation, so the NB-PD rate retains only the $E_\nu^2$ from $\sigma_{CC}R_\mu$. The resulting rate integral is:
\begin{equation}
S_{\mathrm{NB\text{-}PD}} \sim \int dE_\nu\;\sigma_{CC}(E_\nu)\,P_\text{det}(E_\nu)\;\frac{d\phi_\nu^{(\text{beam})}}{dE_\nu} \propto \frac{N_p}{L^2}\;E_\nu^2\;f_\text{horn}\;A_\text{eff}
\label{eq:nbpd_rate}
\end{equation}

This scaling difference is the core reason NB-PD sources remain orders of magnitude below an NB-CM source: the NB-CM accumulates an extra $E_0^2$ from boosted decay kinematics and storage-ring geometry, on top of the shared $E_\nu^2$ from cross-section and muon range.

\begin{table}[H]
\centering
\caption{All Energy Values based on Huber's Illustrative 150~GeV Model}
\label{tab:energy_quantities}
\small
\begin{tabular}{@{}llp{5.5cm}@{}}
\toprule
\textbf{Quantity} & \textbf{Summary Value/Range Used} & \textbf{Description} \\
\midrule
$E_0$ & 150~GeV & Sets neutrino spectrum hardness and beaming angle $\theta_0$ \\[4pt]
$E_\nu$ & 0 to $E_0$ & Appears in NB-CM neutrino flux $\frac{d\phi}{dE_\nu}$ \\[4pt]
$E_\mu$ & $E_-$ to $E_\nu$ & Appears in muon range $R(E_\mu)$ \\[4pt]
$E_\text{min}$ & 10~GeV & \raggedright Ensures trackable secondary muons \arraybackslash\\[4pt]
$E_\theta$ & $E_\nu / (1+2E_\nu\theta_\nu^2)$ & Requiring the secondary $\mu$ within $\theta_\nu$ of the original neutrino \\[4pt]
$\theta_\nu$ & $10^\circ$ & Used to fix $E_- = \max(E_\theta, E_\text{min})$, not the beam divergence \\
\bottomrule
\end{tabular}
\end{table}

Table~\ref{tab:energy_quantities} summarizes the key energy quantities and their roles. The NB-CM baseline for $E_0$ is 25--50~GeV~\cite{ids_nf}, but Huber uses a higher, illustrative 150~GeV benchmark to make the $S \propto E_0^4$ scaling visible. Huber covers muon energies from 20--150~GeV, so 150~GeV is an illustrative upper bound instead of a strict requirement. The absolute NB-CM rate $S = 2.2$~s$^{-1}$ at 150~GeV is taken from Huber's benchmark and used to fix the overall scale (and independently reproduced from the flux integral, Eqn~\ref{eq:app_closure}), and all other $S$ follow from it by the $E_0^4$ (NB-CM) and $E_\nu^2$ (NB-PD) scalings applied to each operating point. The $E_\text{min} = 10$~GeV lower limit enters the NB-CM flux integral alone, while the NB-PD rows scale from their measured operating points and do not involve it.

Taking $\langle y\rangle \sim 0.5$ so that $E_\mu = 0.5\,E_\nu$, the representative energy chains are: for the NB-CM, $E_0\;(150) > E_\nu\;({\sim}50) > E_{\mu}\;({\sim}25) > E_\text{min}\;(10)$~GeV, and for MINOS, $E_\pi\;({\sim}7) > E_\nu\;({\sim}3) > E_\mu\;({\sim}1.5)$~GeV. The NB-CM entry uses the angle-averaged mean $E_\nu \simeq E_0/3$ of the muon-decay spectrum, which is the conservative choice, since the on-axis mean is $0.7\,E_0$.

\section{Information Theory Framework}

\subsection{Pulse-Position Modulation Model}

Huber proposed PPM for one-way neutrino communication~\cite{huber}, where each time frame is divided into $M$ slots with a pulse (neutrino burst) sent in one or a few slots per frame. With a duty factor of $10^{-4}$ for an NB-CM source, $M = 2^{14} \approx 1.6 \times 10^4$ slots per frame, each detected neutrino carries up to 14 bits. For $P$ pulses per frame, the channel is an $M$-ary Poisson erasure channel with capacity:

\begin{equation}
C(P) = \sum_{k=0}^{P}(1-\varepsilon)^{P-k}\,\varepsilon^k\binom{P}{k}\left[\log_2\binom{M}{P} - \log_2\binom{M-P+k}{k}\right]
\label{eq:cap_exact}
\end{equation}

Here $M$ is the number of time slots, $P$ pulses are sent per frame, $S$ is the detected event rate, and the erasure probability per pulse is $\varepsilon = e^{-S/P}$. The outer sum averages over the number $k$ of undetected (erased) pulses, with binomial weight $\binom{P}{k}\varepsilon^k(1-\varepsilon)^{P-k}$ giving the probability that exactly $k$ of the $P$ transmitted pulses are lost. The $\log_2\binom{M}{P}$ term counts the number of distinct $P$-subset patterns that can be encoded in a $M$-slot frame, while the subtracted $\log_2\binom{M-P+k}{k}$ correction removes the residual ambiguity from those $k$ erasures, since a receiver that sees only $P-k$ pulses cannot resolve which of the $\binom{M-P+k}{k}$ compatible completions was originally transmitted. Optimizing over $P$ for a given $S$, the maximum capacity for $M = 2^{14}$ is empirically well-fit by:
\begin{equation}
C(S) = 6.61 \cdot S^{0.74} \;\text{bits/s}
\label{eq:huber_fit}
\end{equation}
in the absence of background~\cite{huber}. The sub-linear exponent reflects diminishing returns from pulse overlap at high rates. The capacity in bit/s is $C = C_\text{frame}/T_f$, where $T_f = M\Delta t$. For $T_f = 1$~s, $C$ equals bits/frame directly. At $S = 10$~events/s, $C \sim \mathcal{O}(10^1)$~bits/s.

Eqn~\ref{eq:huber_fit} applies only for $M = 2^{14}$, assumes perfect timing synchronization, and neglects detector dead time and pile-up. To generalize, we derive the explicit $P(S)$ behavior for arbitrary $M$ below.

\subsection{Generalized Capacity and Optimality Condition}

To generalize Eqn~\ref{eq:huber_fit} to arbitrary $M$, start from the large-$M$ approximation to the erasure channel in which the receiver resolves the transmitted symbol by the position of its first detected pulse. Writing $p_d = 1 - \varepsilon = 1 - e^{-S/P}$ for the probability that a single transmitted pulse is detected, the mean information per frame is the mean number of detected pulses times the bits each one localizes, so
\begin{equation*}
C_\text{frame}(P) \;=\; P\,p_d\,\log_2\!\left(\frac{M}{P}\right)
\;=\; P\,\bigl(1 - e^{-S/P}\bigr)\,\log_2\!\left(\frac{M}{P}\right),
\end{equation*}
because each detected pulse localizes the signal among $M/P$ candidate slots after knowing that $P$ slots are used. Letting $f(P) = P\,(1-e^{-S/P})\,\log_2(M/P)$, the derivative $f'(P) = 0$ follows from the product rule applied to each factor, using
\begin{equation*}
\frac{d}{dP}\bigl(1 - e^{-S/P}\bigr) = -\frac{S}{P^{2}}\,e^{-S/P},
\qquad
\frac{d}{dP}\log_2\!\left(\frac{M}{P}\right) = -\frac{1}{P\ln 2}.
\end{equation*}
Substituting and canceling a common $\ln 2$ with $z = S/P = 1/y$ yields the implicit optimality condition:
\begin{equation}
\left(1 - e^{-1/y} - \frac{1}{y}\,e^{-1/y}\right)\ln\!\left(\frac{M}{Sy}\right) = 1 - e^{-1/y},
\label{eq:optimality}
\end{equation}
where $y = P/S$, so the optimal pulse count per frame is $P^{*}(S) = S\,y^{*}(S, M)$. Substituting $P = Sy$ back into the expression for $C_\text{frame}(P)$ above, the generalized form for the channel capacity at the optimal $y$ is
\begin{equation}
C_\text{frame}(S) \;\approx\; S\,y\,\bigl(1 - e^{-1/y}\bigr)\,\log_2\!\left(\frac{M}{S\,y}\right),
\label{eq:cap_gen}
\end{equation}
which shows quasi-linearity $C(S) \propto S$ when $M \gg S$, with the log term varying slowly. For the $M/S$ values in this paper (ranging from $\sim 10^4$ for the NB-CM to $\sim 10^{13}$ for K2K), the numerical solution of Eqn~\ref{eq:optimality} lies within the window $y^{*} \sim 1$--$4$, and near $y \sim 1$ the capacity reduces to $C_\text{frame}(S) \approx (1-e^{-1})\,S\,\log_2(M/S) \approx 0.632\,S\,\log_2(M/S)$, which balances slot utilization, so that $P < S$ leaves slots unused while $P > S$ causes pile-up. $C$ grows linearly with $S$ but only logarithmically with $M$, so the large $M$ values for MINOS or K2K cannot compensate for their small $S$. Huber's empirical fit (Eqn~\ref{eq:huber_fit}, valid for $M = 2^{14}$) reproduces the exact finite-$M$ erasure-channel capacity (Eqn~\ref{eq:cap_exact}) instead of the large-$M$ approximation that adds the bits from each detected pulse independently, and for the NB-CM benchmark $S = 2.2$~s$^{-1}$ it returns $C \approx 11.85$~bit/s. Optimized over $y$, Eqn~\ref{eq:cap_gen} itself gives ${\approx}\,21$~bit/s at this benchmark and is an upper estimate. The NB-CM capacities shown throughout use Eqn~\ref{eq:huber_fit}, while the NB-PD entries use the large-$M$ Eqn~\ref{eq:cap_gen}, because their $M \sim 10^5$ to $10^6$ falls outside Eqn~\ref{eq:huber_fit}'s $M = 2^{14}$ calibration.

\section{Power, Energy, and Experimental Source Results}

\subsection{Power and Energy Per Bit Benchmarks}

Even if a source can reach the desired bit rate, it must do so at practical power levels. Table~\ref{tab:power} compares the wall-plug power and energy per bit across sources.

\begin{table}[H]
\centering
\caption{Power Consumption Parameters (Energy per bit, Wall-Plug Power) and Capacity Comparison}
\label{tab:power}
\footnotesize
\begin{tabular}{@{}lcccc@{}}
\toprule
\textbf{Experiment} & \textbf{Beam Power} & \textbf{Wall-plug Power} & \textbf{Capacity (bit/s)} & $\mathbf{E_\text{bit}}$ \textbf{(J/bit)} \\
\midrule
NB-CM (150~GeV) & ${\sim}4$~MW & 65~MW & 11.85 & $5.5 \times 10^6$ \\
MINOS & ${\sim}0.4$~MW & 4~MW & $4.5 \times 10^{-4}$ & $9 \times 10^9$ \\
K2K & ${\sim}5$~kW & ${\sim}50$~kW & $1.8 \times 10^{-5}$ & $3 \times 10^9$ \\
NOvA (upgraded NuMI) & ${\sim}0.7$~MW & ${\sim}7$~MW & $2 \times 10^{-3}$ & $3 \times 10^9$ \\
\bottomrule
\end{tabular}
\end{table}

The energy per bit equation is:
\begin{equation}
E_\text{bit} = P_\text{wall-plug} / C
\end{equation}
where $P_\text{wall-plug}$ is the total site power. Table~\ref{tab:power} assumes 10\% wall-plug-to-beam efficiency, consistent with MW-class proton drivers~\cite{grillenberger}. For the NB-CM, the 65~MW shown here corresponds to an effective ${\sim}6\%$, since it also carries six-dimensional cooling and cryogenics beyond the proton driver. The NB-CM requires an additional 2.4~MW for muon acceleration, yet its $E_\text{bit} \sim 10^6$~J/bit is $\approx$ 2.5 to 3.5 orders of magnitude better than NB-PD sources such as K2K, MINOS, and the 700~kW upgraded NuMI serving NOvA~\cite{numi_beam}, which all lie at $10^9$--$10^{10}$~J/bit. Converted to cost per bit at the US industrial electricity price \$0.09/kWh ($2.5\times10^{-8}$~\$/J), this is ${\sim}$\$0.14/bit for the NB-CM against \$50 to \$500/bit for the NB-PD sources, a factor of ${\approx}\,3{\times}10^{2}$ to $3{\times}10^{3}$. A muon collider (${\sim}190$~MW for 10~TeV~\cite{muon_collider_power}) would be superior still. Even optimistic NB-CM scenarios remain energetically expensive, making beam power a key design limitation.

\subsection{Master Parameter Comparison Across Experiments}
\label{sec:master}

The tables below list how each parameter varies across source types, with modern NB-PD experiments (T2K, NOvA, DUNE) included alongside MINOS and K2K. The MINOS and NOvA beam parameters are taken from the NuMI facility specifications~\cite{numi_beam}.

\begin{figure}[H]
\centering
\resizebox{\textwidth}{!}{%
\begin{tikzpicture}[x=1cm, y=1.35cm, font=\small]
  \def\xmax{20} \def\ymax{6.4}
  \draw[color=gray!40, thin] (0,0) rectangle (\xmax,\ymax);
  \foreach \dec in {1,2,3,4,5,6}{
     \draw[color=gray!25, very thin, dashed] (0,\dec) -- (\xmax,\dec);
  }
  \foreach \dec/\l in {0/$10^{6}$, 1/$10^{7}$, 2/$10^{8}$, 3/$10^{9}$, 4/$10^{10}$, 5/$10^{11}$}{
     \draw[line width=0.5pt] (-0.12, \dec) -- (0.12, \dec);
     \node[left, font=\small] at (-0.18, \dec) {\l};
  }
  \node[rotate=90, font=\normalsize] at (-2.35, 3.0) {$E_{\mathrm{bit}}$ [J/bit]};
  \draw[line width=0.8pt] (\xmax,0) -- (\xmax,\ymax);
  \foreach \dec/\l in {0/\$0.025, 1/\$0.25, 2/\$2.50, 3/\$25, 4/\$250, 5/\$2500}{
     \draw[line width=0.5pt] (\xmax-0.12,\dec) -- (\xmax+0.12,\dec);
     \node[right, font=\small] at (\xmax+0.2,\dec) {\l};
  }
  \node[rotate=-90, font=\normalsize] at (\xmax+2.45, 3.0) {Cost per bit};
  \fill[AccentRed, draw=AccentRed!55!black, line width=0.7pt] (0.8,0) rectangle (2.8,3.477);
  \node[above, font=\small, color=AccentRed!55!black] at (1.8,3.477) {$3.0\!\times\!10^{9}$};
  \node[below, font=\small\bfseries] at (1.8,-0.12) {K2K};
  \fill[AccentRed, draw=AccentRed!55!black, line width=0.7pt] (3.8,0) rectangle (5.8,3.954);
  \node[above, font=\small, color=AccentRed!55!black] at (4.8,3.954) {$9.0\!\times\!10^{9}$};
  \node[below, font=\small\bfseries] at (4.8,-0.12) {MINOS};
  \fill[AccentRed, draw=AccentRed!55!black, line width=0.7pt] (6.8,0) rectangle (8.8,3.477);
  \node[above, font=\small, color=AccentRed!55!black] at (7.8,3.477) {$3.0\!\times\!10^{9}$};
  \node[below, font=\small\bfseries] at (7.8,-0.12) {NOvA};
  \fill[AccentRed, draw=AccentRed!55!black, line width=0.7pt] (9.8,0) rectangle (11.8,4.301);
  \node[above, font=\small, color=AccentRed!55!black] at (10.8,4.301) {$2.0\!\times\!10^{10}$};
  \node[below, font=\small\bfseries] at (10.8,-0.12) {T2K};
  \fill[AccentRed, draw=AccentRed!55!black, line width=0.7pt] (12.8,0) rectangle (14.8,3.301);
  \node[above, font=\small, color=AccentRed!55!black] at (13.8,3.301) {$2.0\!\times\!10^{9}$};
  \node[below, font=\small\bfseries] at (13.8,-0.12) {DUNE};
  \fill[UCLAGold, draw=UCLADarkBlue, line width=1.4pt] (15.8,0) rectangle (17.8,0.740);
  \node[above, font=\small\bfseries, color=UCLADarkBlue] at (16.8,0.740) {$5.5\!\times\!10^{6}$};
  \node[below, font=\small\bfseries, color=UCLADarkBlue] at (16.8,-0.12) {NB-CM};
  \node[below, font=\small, color=UCLADarkBlue] at (16.8,-0.7) {(150 GeV)};
  \draw[<->, line width=1pt, color=UCLADarkBlue] (18.6,0.740) -- (18.6,3.5);
  \node[font=\small\bfseries, color=UCLADarkBlue, align=center, anchor=south] at (18.6,3.55) {$\sim\!10^{3}$\\gap};
\end{tikzpicture}}
\caption{Energy per bit $E_\text{bit} = P_\text{wall-plug}/C$ for the five NB-PD experiments and the 150~GeV NB-CM benchmark (Table~\ref{tab:power}). All NB-PD sources cluster between $10^9$ and $10^{10}$~J/bit, while the NB-CM, at $5.5 \times 10^6$~J/bit, is roughly three orders of magnitude lower, directly reflecting the $E_0^4$ rate advantage. The right-hand side axis converts $E_\text{bit}$ to cost per bit at the US industrial electricity price \$0.09/kWh ($2.5\times10^{-8}$~\$/J), giving ${\sim}$\$0.14/bit for the NB-CM against \$50 to \$500/bit for the NB-PD sources.}
\label{fig:ebit}
\end{figure}
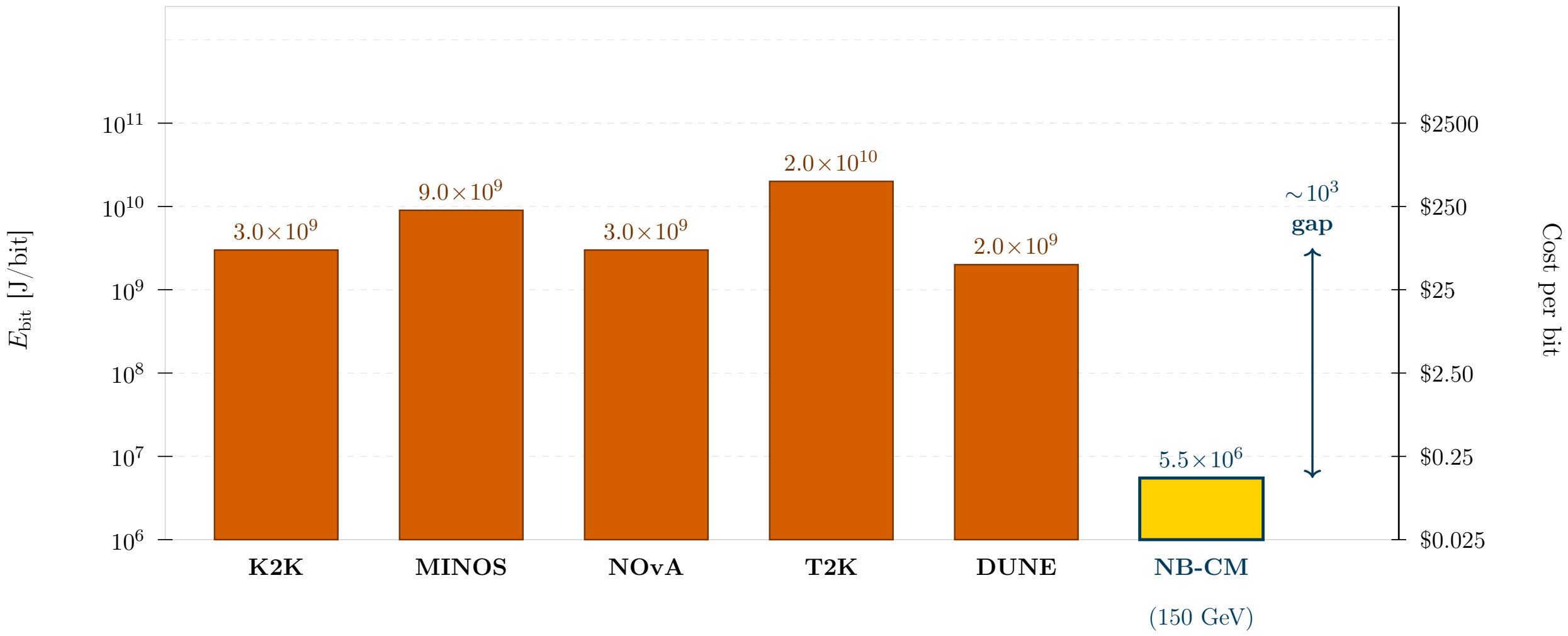

\begin{center}
\captionsetup{hypcap=false,belowskip=6pt}%
\captionof{table}{Master Parameter Tables for NB-PD Sources and NB-CM. Each sub-table lists the source, detector, and information theory parameters for a pair of experiments. The event rate $S$ and capacity $C$ are the primary feasibility metrics, computed from the signal rate scaling laws (Eqns~\ref{eq:nbcm_rate}--\ref{eq:nbpd_rate}) and PPM capacity (Eqn~\ref{eq:huber_fit} for the NB-CM benchmark, the large-$M$ Eqn~\ref{eq:cap_gen} for the NB-PD entries). All NB-PD values assume existing experimental configurations, while the 150~GeV NB-CM column represents Huber's illustrative upper-bound benchmark. The listed $E_\text{bit}$ is computed from the exact $P_\text{wall}$ and $C$ and then rounded independently, so evaluating $P_\text{wall}/C$ from the displayed rounded entries can differ from it slightly. Figure~\ref{fig:ebit} plots these same listed values. The NB-CM $E_\nu$ entry is the angle-averaged mean $E_0/3$ of the muon-decay spectrum.}

\label{tab:master}
\footnotesize
\begin{tabular*}{\textwidth}{@{\extracolsep{\fill}}lcc@{}}
\toprule
\textbf{Parameter} & \textbf{MINOS} & \textbf{K2K} \\
\midrule
Stored muon / parent pion energy $E_0$ [GeV] & $\sim 7$ & $\sim 3$ \\
Peak $\nu$ energy $E_\nu$ [GeV] & $\sim 3$ & $\sim 1.3$ \\
Beaming half-angle $\theta_0$ [deg] & $\sim 0.6$ & $\sim 0.6$ \\
Inclusive CC cross section $\sigma_{CC}$ [cm$^2$] & $\sim 2.0 \times 10^{-38}$ & $\sim 0.9 \times 10^{-38}$ \\
Secondary $\mu$ energy $E_\mu$ [GeV] & $\sim 1.5$ & $\sim 0.7$ \\
$\mu$ range in water $R_\mu$ [m] & $\sim 6$ & $\sim 3$--$4$ \\
Effective area $A_\text{eff}$ [m$^2$] & $\sim 10^3$ & $\sim 10^3$ \\
Baseline $L$ [km] & 735 & 250 \\
Event rate $S$ (detected $\mu$/s) & $2 \times 10^{-5}$ & $7 \times 10^{-7}$ \\
PPM slots $M$ (1~s frame) & $1.3 \times 10^5$ & $2 \times 10^6$ \\
Capacity $C$ (bits/s, $y \simeq 1$) & $4.5 \times 10^{-4}$ & $1.8 \times 10^{-5}$ \\
Beam power on target [MW] & $\sim 0.4$ & $\sim 0.005$ \\
Wall-plug power [MW] (10\% eff.) & $\sim 4$ & $\sim 0.05$ \\
Energy per bit $E_\text{bit}$ [J/bit] & $\sim 9 \times 10^9$ & $\sim 3 \times 10^9$ \\
\bottomrule
\end{tabular*}
\end{center}

\begin{center}
\footnotesize
\begin{tabular*}{\textwidth}{@{\extracolsep{\fill}}lcc@{}}
\toprule
\textbf{Parameter} & \textbf{T2K} & \textbf{NOvA} \\
\midrule
Stored muon / parent pion energy $E_0$ [GeV] & $\sim 3$ & $\sim 10$ \\
Peak $\nu$ energy $E_\nu$ [GeV] & $\sim 0.6$ & $\sim 2$ \\
Beaming half-angle $\theta_0$ [deg] & $\sim 0.6$ & $\sim 0.6$ \\
Inclusive CC cross section $\sigma_{CC}$ [cm$^2$] & $\sim 0.4 \times 10^{-38}$ & $\sim 1.3 \times 10^{-38}$ \\
Secondary $\mu$ energy $E_\mu$ [GeV] & $\sim 0.3$ & $\sim 1.0$ \\
$\mu$ range in water $R_\mu$ [m] & $\sim 2$ & $\sim 5$ \\
Effective area $A_\text{eff}$ [m$^2$] & $\sim 10^3$ & $\sim 10^3$ \\
Baseline $L$ [km] & 295 & 810 \\
Event rate $S$ (detected $\mu$/s) & $\sim 1 \times 10^{-5}$ & $\sim 1 \times 10^{-4}$ \\
PPM slots $M$ (1~s frame) & $\sim 10^5$ & $\sim 10^5$ \\
Capacity $C$ (bits/s, $y \simeq 1$) & $\sim 3 \times 10^{-4}$ & $\sim 2 \times 10^{-3}$ \\
Beam power on target [MW] & $\sim 0.5$ & $\sim 0.7$ \\
Wall-plug power [MW] (10\% eff.) & $\sim 5$ & $\sim 7$ \\
Energy per bit $E_\text{bit}$ [J/bit] & $\sim 2 \times 10^{10}$ & $\sim 3 \times 10^{9}$ \\
\bottomrule
\end{tabular*}

\vspace{0.15cm}

\begin{tabular*}{\textwidth}{@{\extracolsep{\fill}}lcc@{}}
\toprule
\textbf{Parameter} & \textbf{DUNE} & \textbf{NB-CM (150~GeV)} \\
\midrule
Stored muon / parent pion energy $E_0$ [GeV] & $\sim 7$ & 150 \\
Peak $\nu$ energy $E_\nu$ [GeV] & $\sim 1$--$5$ & $\sim 50$ \\
Beaming half-angle $\theta_0$ [deg] & $\sim 0.6$ & $\sim 0.04$ \\
Inclusive CC cross section $\sigma_{CC}$ [cm$^2$] & $\sim 2.0 \times 10^{-38}$ & $\sim 3.4 \times 10^{-37}$ \\
Secondary $\mu$ energy $E_\mu$ [GeV] & $\sim 2$ & $\sim 25$ \\
$\mu$ range in water $R_\mu$ [m] & $\sim 10$ & $\sim 100$ \\
Effective area $A_\text{eff}$ [m$^2$] & $\sim 10^4$ & $\sim 10^3$ \\
Baseline $L$ [km] & 1300 & $10^4$ \\
Event rate $S$ (detected $\mu$/s) & $\sim 4 \times 10^{-4}$ & 2.2 \\
PPM slots $M$ (1~s frame) & $\sim 10^5$ & $\sim 10^4$ \\
Capacity $C$ (bits/s, $y \simeq 1$) & $\sim 6 \times 10^{-3}$ & $\sim 12$ \\
Beam power on target [MW] & $\sim 1.2$ & $\sim 4$ \\
Wall-plug power [MW] (10\% eff.) & $\sim 12$ & $\sim 65$ \\
Energy per bit $E_\text{bit}$ [J/bit] & $\sim 2 \times 10^{9}$ & $\sim 5.5 \times 10^6$ \\
\bottomrule
\end{tabular*}
\end{center}
\vspace{0.2cm}

The master tables show that MINOS and K2K, with few-GeV beams, achieve $S \sim 10^{-7}$--$10^{-5}$~s$^{-1}$ and $C \sim 10^{-5}$--$10^{-4}$~bit/s. Modern experiments (T2K, NOvA, DUNE) improve to $S \sim 10^{-5}$--$10^{-4}$~s$^{-1}$ and $C \sim 10^{-4}$--$10^{-3}$~bit/s through larger detector mass and higher beam power, but remain in the sub-GeV to few-GeV regime optimized for oscillation physics. The $E_0 = 150$~GeV NB-CM, by contrast, achieves $S \sim \mathcal{O}(1)$~s$^{-1}$ and $C \sim 10$~bit/s, $10^3$--$10^5$ times higher, owing to its $E_0^4$ scaling and storage-ring geometry. Beyond the rates themselves, three parameters contribute to the NB-CM advantage: a ${\sim}15\times$ tighter beaming angle $\theta_0$ ($0.6^\circ$ for NB-PD versus $0.04^\circ$ for the 150~GeV NB-CM), a ${\sim}20\times$ larger inclusive CC cross section at the higher $E_\nu$, and a ${\sim}10$--$30\times$ longer secondary-muon range in water. Compounded with the Earth-diameter NB-CM baseline, these compress the energy cost from $\sim 10^{9}$--$10^{10}$~J/bit for every current NB-PD experiment down to $\sim 10^{6}$--$10^{7}$~J/bit for the NB-CM, a $\approx$ 2.5 to 3.5 order of magnitude ratio that reflects the $E_0^4$ scaling instead of any incremental detector improvement. The 2012 Fermilab demonstration sent ``NEUTRINO'' via the NuMI beam and MINERvA detector over 1~km at only 0.1~bit/s with 1\% errors~\cite{stancil}, far short of the $C \sim 1$--$100$~bit/s feasibility window. The 2025 study noted in \S1~\cite{geitz2025} takes the opening angle from the decay kinematics, $\theta_\nu \approx m_\pi/E_\pi$, while the value used here follows the transverse momentum, $\theta_0 = p_T/p_L$. Since $p_L \simeq E_\pi$ for a relativistic pion and the rate scales as $\theta^{-2}$, the decay angle increases the predicted rate by $(p_T/m_\pi)^2$, independent of beam energy. Their detected count, specific to pion-decay beams, also takes the array's full frontal area, 2 to 3 orders above the reconstructed $A_\text{eff}$ used here.

\section{Polarization and Background}

\subsection{Muon Polarization Effects}

When stored muons carry a net longitudinal polarization $P_\mu$, the Michel spectrum~\cite{michel} becomes asymmetric in the forward direction:
\begin{equation}
\frac{d^2N_\nu}{dx\,d\Omega} \propto x^2\left[(3-2x) + P_\mu(1-2x)\cos\theta\right]
\end{equation}
where $x = 2E_\nu/m_\mu$ and $\theta$ is the angle between neutrino momentum and muon spin~\cite{geer}. For $\cos(\theta) = 1$ (forward cone), boosting to the lab gives the net CC event rate:
\begin{equation}
S(P_\mu) = N_T \int dE_\nu\;\sigma(E_\nu)\;\epsilon(E_\nu)\;\frac{d\phi_\nu}{dE_\nu}(P_\mu)
\end{equation}
where $N_T$ is the number of targets and $\epsilon(E_\nu)$ is constant. Exploiting the shared $x$-dependence of the flux and Michel spectrum:
\begin{equation}
S(P_\mu) \propto \int_0^1 dx\;x^2\,x\left[(3-2x) + P_\mu(1-2x)\right]
\end{equation}

The unpolarized rate $S_0$ is the first term of the integral, thus the polarization rate ratio is:
\begin{equation}
\frac{S(P_\mu)}{S_0} = 1 + \kappa\,P_\mu
\end{equation}
with $\kappa \approx -3/7$. For realistic polarizations $|P_\mu| \approx 0.2$--$0.3$~\cite{blondel}, the fractional rate change is ${\approx}10\%$, producing an $\mathcal{O}(10$--$20\%)$ change in the PPM capacity (Eqn~\ref{eq:cap_gen}), with positive $P_\mu$ reducing the rate and negative $P_\mu$ enhancing it. Physically, the sign reflects muon helicity: for negative $P_\mu$ the spin is antiparallel to the momentum, so the helicity-correlated component of the Michel spectrum enhances the forward neutrino flux, while for positive $P_\mu$ the spin aligns with the momentum and the forward component is suppressed. Although the correction is at the ${\sim}10\%$ level and does not shift the feasibility boundary, it would need to be accounted for in any detailed system design.

\subsection{Background Analysis and Global Ocean Coverage}

A valid track requires geometric alignment, directional consistency on the Cherenkov cone (angular resolution $\delta\theta$), and timing coincidence (window $\delta t$). The number of distinct valid tracks is
\begin{equation}
m = \frac{\delta\theta_\nu^2\;A_\text{eff}\;\delta t^{-1}\;\Delta T}{\delta\theta^2\;\delta x^2}
\end{equation}
where $\delta\theta_\nu$ bounds the beam direction, $\delta x$ is the spatial resolution with $\tan(\delta\theta) = \delta x / l_p$, and $l_p$ is the photodetector length. Huber obtains $m \sim 10^{18}$ for $l_p = 100$~m and $\delta t = 1$~ns~\cite{huber}, assuming a 100\% duty cycle. For realistic duty cycles of $10^{-4}$, $m(D) = D\,m(D{=}1)$ reduces by ${\sim}10^4$.

The isotropic photon background rate $b$ produces accidental hits $B_1 = b\,A_p\,\delta t\,\delta\theta^2$ per detector window, where $A_p$ is the photodetector area. The effective fake-track rate is $B_\text{eff} = m(B_1)^k$ for $k$ hits per track. Imposing $B_\text{eff} \leq \epsilon = 10^{-3}$ gives the maximum tolerable background:
\begin{equation}
b_\text{max} = \frac{\epsilon^{1/k}}{A_p\,\delta\theta^2\,\delta t\;m^{1/k}}
\label{eq:bmax}
\end{equation}

Setting $B_\text{eff} \ll 1$ reduces Eqn~\ref{eq:bmax} to Huber's stated inequality for the tolerable photon rate, and shows the qualitative scaling of $b_\text{max}$: it is relaxed by tighter angular resolution $\delta\theta$, shorter timing windows $\delta t$, and a larger number of photon hits per valid track $k$, while it tightens with a larger photodetector area $A_p$ and more candidate trajectories $m$. The photon background rate varies with the time of day:
\begin{align}
b_\text{day}(d) &= b_0 + b'\,e^{-d/\lambda_\text{att}} \notag\\
b_\text{night}(d) &\approx b_0 + b'_\text{moon}\,e^{-d/\lambda_\text{att}}
\end{align}
where $d$ is depth, $b_0$ is the depth-independent floor rate, $b'$ ($b'_\text{moon}$) is the sunlight (moonlight) normalization, and $\lambda_\text{att} \approx 45$--$70$~m is the optical attenuation length in clear seawater. Deep deployments satisfy $b < b_\text{max}$ both day and night. Shallower sites may require a reduced duty cycle $D$ during daytime, and transient bioluminescence bursts are handled by short intermittent veto windows. Mis-reconstructed tracks from atmospheric muons or cosmic ray showers are captured by the same $m(B_1)^k$ scaling and suppressed to the $\epsilon = 10^{-3}$ level.

Atmospheric $\nu_\mu$ from cosmic-ray air showers are the only irreducible in-beam background. The acceptance cone follows the charged-current opening angle $\theta_{\nu\mu}\approx\sqrt{m_p/E_\nu}$, at most about $8^\circ$ at $50$~GeV and is far wider than the ${\sim}1^\circ$ track resolution. Within it, their flux above
10~GeV~\cite{honda} is only ${\sim}10^{-7}$ of the beam fluence, an upper bound on the background-to-signal ratio, since most atmospheric events arrive at lower energy, where $\sigma_{CC}$ and $A_\text{eff}$ are smaller. The PPM timing gate, which counts events only in the known signal slots of width $\Delta t \approx 0.1$~ms, further suppresses the atmospheric neutrino rate well below the signal.

Beyond lowering the rate, this coincidence identifies the transmitter. An event counts only when three independent measurements agree: arrival in a pre-agreed PPM slot, the known beam energy, and a muon track pointing back toward the source within $\theta_{\nu\mu}$. Uncorrelated hits pass the timing gate only at the duty fraction $\Delta t/T_f \approx 10^{-4}$, and the up-going selection removes the ${\sim}2.7$~kHz of down-going cosmic-ray muons~\cite{icecube_inst}, which is some $10^3$ times the beam signal. A beam from elsewhere in the sky fails the direction cut, and any beam aimed along the same path arrives at a random phase relative to the agreed slots, missing them. Thus, each event is traced back to a single transmitter.

\begin{table}[H]
\centering
\caption{Global ocean coverage for target data rates in an NB-CM source, comparing realistic $m = 10^{14}$ and Huber's $m = 10^{18}$ background assumptions}
\label{tab:ocean_coverage}
\begin{tabular}{@{}lccc@{}}
\toprule
\textbf{Target Capacity} & \textbf{Day} & \textbf{Direct} & \textbf{Night} \\
\midrule
1 bps & 90\% vs \textit{90\%} & 97\% vs \textit{100\%} & ${\sim}100\%$ vs \textit{100\%} \\
10 bps & 65\% vs \textit{40\%} & 85\% vs \textit{73\%} & ${\sim}100\%$ vs \textit{100\%} \\
100 bps & 12\% vs \textit{4\%} & 30\% vs \textit{2\%} & 40\% vs \textit{28\%} \\
\bottomrule
\end{tabular}
\end{table}

In Table~\ref{tab:ocean_coverage}, plain text values use realistic $m = 10^{14}$, while italicized values reproduce Huber's $m = 10^{18}$. \textbf{Day}: Cherenkov detection with sunlight backgrounds. \textbf{Direct}: hull-mounted muon detectors (time-independent). \textbf{Night}: Cherenkov with reduced optical backgrounds. Each entry is the percentage of ocean area where the background is low enough to achieve the target capacity. The smaller $m$ expands viable ocean coverage, especially at night and in direct-detection mode. An NB-CM system can sustain ${\sim}1$--$100$~bit/s over a large fraction of Earth's oceans.

The beam direction is frozen at construction, since reaching a receiver at baseline $L$ requires the production straight to dip by $\arcsin(L/2R_\oplus)$ with $R_\oplus = 6378$~km, which gives $51.6^\circ$ at $L = 10^4$~km and $57.6$~mrad at NuMI's $734$~km baseline, against the $58$~mrad it is built to~\cite{numi_beam}. The beam spot gives the operating window, of radius $L\theta_0 = 7.0$~km at $L = 10^4$~km and $E_0 = 150$~GeV, so a receiver crossing it at speed $v$ stays illuminated for at most $2L\theta_0/v$. The main binding constraint is the source intensity $N_\mu f_\text{straight} \sim 10^{14}$~s$^{-1}$.

\section{Energy Scaling and Feasibility}

\subsection{NB-PD vs NB-CM Energy Scaling Comparisons}

\begin{table}[H]
\centering
\caption{Approximate Feasibility requirements for NB-PD experiments to reach $C = 1$~bps, compared alongside a 50~GeV NB-CM. The $C = 1$~bit/s threshold is evaluated with the large-$M$ capacity (Eqn~\ref{eq:cap_gen}) for all sources, giving a uniform comparison.}
\label{tab:feasibility_req}
\small
\begin{tabular}{@{}lcccc@{}}
\toprule
\textbf{Quantity} & \textbf{MINOS} & \textbf{K2K} & \textbf{T2K} & \textbf{NB-CM} \\
\midrule
Frame size $M$ & $1.3 \times 10^5$ & $2.0 \times 10^6$ & $1.0 \times 10^5$ & $10^4$ \\
Current peak $E_{\nu,0}$ [GeV] & 3 & 1.3 & 0.6 & 16.7 \\
Current rate $S_0$ [s$^{-1}$] & $2.2 \times 10^{-5}$ & $7 \times 10^{-7}$ & $1 \times 10^{-5}$ & $2.7 \times 10^{-2}$ \\
$S_\text{req}$ for $C = 1$~bps [s$^{-1}$] & $7.7 \times 10^{-2}$ & $6.4 \times 10^{-2}$ & $7.8 \times 10^{-2}$ & $9.5 \times 10^{-2}$ \\
Rate scaling $S_\text{req}/S_0$ & $3.50 \times 10^3$ & $9.14 \times 10^4$ & $7.80 \times 10^3$ & 3.5 \\
$E_\nu$ for $C = 1$~bps [GeV] & $1.78 \times 10^2$ & $3.93 \times 10^2$ & $5.30 \times 10^1$ & $2.29 \times 10^1$ \\
Energy scaling $E_\nu/E_{\nu,0}$ & $5.9 \times 10^1$ & $3.0 \times 10^2$ & $8.8 \times 10^1$ & 1.4 \\
\bottomrule
\end{tabular}
\end{table}

Table~\ref{tab:feasibility_req} translates the master-table parameters into concrete requirements for $C = 1$~bit/s. MINOS and K2K need rate boosts of $S_\text{req}/S_0 \sim 10^3$--$10^4$, requiring energy increases by factors of ${\sim}60$--$300$ to $E_\nu \sim 200$--$400$~GeV. T2K requires a factor of ${\sim}90$ to reach $E_\nu \sim 50$~GeV. In contrast, the NB-CM at $E_{\nu,0} \approx 16.7$~GeV needs only a factor of ${\sim}1.4$ (to ${\sim}23$~GeV) to reach $C = 1$~bit/s, reflecting its higher baseline rate and steeper energy scaling.

\begin{table}[H]
\centering
\caption{Comparison with Conventional Radio Communication}
\label{tab:radio_comparison}
\small
\resizebox{\textwidth}{!}{%
\begin{tabular}{@{}lccc@{}}
\toprule
\textbf{Source} & \textbf{Carrier freq.\ / energy} & \textbf{Data rate $C$ [bps]} & \textbf{Typical baseline} \\
\midrule
ELF radio & $f \leq 100$~Hz & $C \ll 1$ & $10^3$--$10^4$~km \\
VLF radio & $f \sim 20$~kHz & $C \sim 50$--$200$ & $10^3$--$10^4$~km \\
VHF/UHF ground links & $f \sim$~MHz--GHz & $C \sim 10^3$--$10^6$ & $\leq 10^2$~km \\
NB-CM & $E_0 = 150$~GeV & $C \sim 10$ & $\sim 10^4$~km \\
NB-CM (baseline) & $E_0 = 50$~GeV & $C \approx 0.5$ & $\sim 10^4$~km \\
\bottomrule
\end{tabular}%
}
\end{table}

Table~\ref{tab:radio_comparison} shows that conventional radio spans
$C \ll 1$ to $10^6$~bits/s over $\lesssim 10^2$--$10^4$~km~\cite{barr,radio_fundamentals}, while even an optimistic 150~GeV NB-CM reaches only $C \sim 10$~bits/s ($C \approx 0.5$~bits/s at the IDS-NF baseline of 50~GeV). ITU nomenclature places VLF at $3$ to $30$~kHz~\cite{itu_v431}. Neutrino rates are intrinsically orders of magnitude below radio, yet the channel is uniquely valuable at long distances for physical reasons that radio cannot match. Neutrinos travel in nearly straight lines through the Earth's interior with negligible absorption, giving near light speed latency for signals that pass through the planet instead of along its surface. The signal is also immune to ionospheric disruption, geomagnetic storms, atmospheric attenuation, and deep water opacity, so link quality remains independent of weather, solar activity, and most forms of jamming. A tightly collimated beam cannot be intercepted without another detector of comparable size and sensitivity, giving it a low probability of intercept (LPI) channel. The beam spot, of area $A_\text{spot} = \pi(L\theta_0)^2 \approx 156$~km$^2$ with $\theta_0 = m_\mu/E_0$, is only ${\sim}14$~km across at $L = 10^4$~km and $E_0 = 150$~GeV (note $\theta_0$ is taken as the beam half-angle, while Huber's 40~km$^2$ uses $\theta_0$ as the full cone angle). It covers a fraction ${\sim}4\times10^{-7}$ of the Earth's ${\sim}3.6\times10^8$~km$^2$ ocean (71\% of the $4\pi R^2$ surface), so interception is confined to receivers within that spot. Synchronization requires only that the two clocks agree to within the PPM slot width $\Delta t = T_f/M \approx 0.1$~ms ($M \sim 10^4$, $T_f = 1$~s). In practice, a pre-synchronized atomic clock at $10^{-12}$ fractional accuracy, within reach of commercial rubidium standards~\cite{rubidium_clock}, drifts by only a few microseconds per month, far inside one slot, so the link stays synchronized for months without any external reference. On the other hand, decoding is a separate data-layer phenomenon: PPM carries no encryption of its own, so an encryption protocol layer applied to the bitstream before modulation is sufficient. These properties enable relay free communication with polar or deep space stations when the Earth itself blocks visibility, precise time and location distribution for globally distributed sensor networks, and data relay through regions where surface infrastructure has been lost. Low latency motivates interest in such links for time-critical applications. The advantage specific to neutrinos is the chord: at $L = 10^4$~km the straight path through the Earth is $9005$~km against a $10^4$~km great-circle surface path, which saves ${\sim}3.3$~ms at $c$. The further $15.6$~ms that a neutrino gains on silica fiber comes from the refractive index of glass. Delivering one bit inside the $3.3$~ms chord window requires ${\sim}300$~bit/s, above the $1$ to $100$~bit/s window reached here.

Since existing NB-PD sources are not optimized for high energies, we fix their non-energy parameters and scale neutrino energies upward. The scaled capacity is:
\begin{equation}
C(E_\nu) = C_0\left(\frac{E_\nu}{E_{\nu,0}}\right)^2
\label{eq:nbpd_escale}
\end{equation}
where $C_0$ and $E_{\nu,0}$ represent the standard original capacity and neutrino energy. Note that this scaling assumes $S \ll M$, so the logarithmic PPM factor $\log_2(M/S)$ remains approximately constant. When $S$ becomes a sizable fraction of $M$, the capacity grows slower than $E_\nu^2$ due to PPM frame saturation effects (see Table~\ref{tab:pion_scaling} footnote).

With all non-energy parameters fixed, the $S \propto E_\nu^2$ scaling causes NB-PD capacities to grow slowly from $10^{-5}$--$10^{-3}$~bits/s. Modern beams (T2K, NOvA, DUNE) reach $C \sim 1$~bit/s only at $E_\nu \sim 60$--$100$~GeV, while MINOS and K2K require $E_\nu \sim 100$--$300$~GeV. In contrast, the NB-CM (Table~\ref{tab:factory_scaling}) achieves feasible capacities already at $E_0 \sim 50$--$150$~GeV, reflecting its steeper $E_0^4$ scaling (with $E_\nu \sim E_0/3$, NB-CM capacities grow two powers faster). Here, $E_\nu \sim E_0/3$ is the angle-averaged mean of the muon-decay $\nu_\mu$ spectrum, which extends up to the endpoint $E_0$. On the beam axis, the spectrum is harder: $d\phi/dE_\nu \propto x^2(3-2x)$ with $x = E_\nu/E_0$ gives $\langle x\rangle = 0.7$, twice the angle-averaged value, so the $E_0/3$ values throughout are conservative.

\begin{table}[H]
\centering
\caption{NB-PD Energy Scaling Comparisons}
\label{tab:pion_scaling}
\footnotesize
\renewcommand{\arraystretch}{0.9}
\begin{minipage}{0.45\textwidth}
\centering
\textbf{MINOS-like NB-PD:}\\
Rate and Capacity versus $E_\nu$.\\[0.2cm]
\begin{tabular}{@{}ccc@{}}
\toprule
$E_\nu$ [GeV] & $S$ [s$^{-1}$] & $C$ [bit\;s$^{-1}$] \\
\midrule
3 & $2.2 \times 10^{-5}$ & $4.5 \times 10^{-4}$ \\
10 & $2.4 \times 10^{-4}$ & $5.0 \times 10^{-3}$ \\
50 & $6.1 \times 10^{-3}$ & $1.3 \times 10^{-1}$ \\
100 & $2.4 \times 10^{-2}$ & $5.0 \times 10^{-1}$ \\
500 & $6.1 \times 10^{-1}$ & $1.3 \times 10^{1}$ \\
5000 & $6.1 \times 10^{1}$ & $1.3 \times 10^{3}$ \\
50000 & $6.1 \times 10^{3}$ & $1.7 \times 10^{4}$$^\dagger$ \\
\bottomrule
\end{tabular}
\end{minipage}
\hfill
\begin{minipage}{0.45\textwidth}
\centering
\textbf{K2K-like NB-PD:}\\
Rate and Capacity versus $E_\nu$.\\[0.2cm]
\begin{tabular}{@{}ccc@{}}
\toprule
$E_\nu$ [GeV] & $S$ [s$^{-1}$] & $C$ [bit\;s$^{-1}$] \\
\midrule
1.3 & $7.0 \times 10^{-7}$ & $1.8 \times 10^{-5}$ \\
10 & $4.1 \times 10^{-5}$ & $1.1 \times 10^{-3}$ \\
50 & $1.0 \times 10^{-3}$ & $2.7 \times 10^{-2}$ \\
100 & $4.1 \times 10^{-3}$ & $1.1 \times 10^{-1}$ \\
500 & $1.0 \times 10^{-1}$ & $2.7 \times 10^{0}$ \\
5000 & $1.0 \times 10^{1}$ & $2.7 \times 10^{2}$ \\
50000 & $1.0 \times 10^{3}$ & $2.7 \times 10^{4}$ \\
\bottomrule
\end{tabular}
\end{minipage}

\vspace{0.5cm}

\begin{minipage}{0.45\textwidth}
\centering
\textbf{T2K-like NB-PD:}\\
Rate and Capacity versus $E_\nu$.\\[0.2cm]
\begin{tabular}{@{}ccc@{}}
\toprule
$E_\nu$ [GeV] & $S$ [s$^{-1}$] & $C$ [bit\;s$^{-1}$] \\
\midrule
0.6 & $1.0 \times 10^{-5}$ & $3.0 \times 10^{-4}$ \\
10 & $2.8 \times 10^{-3}$ & $8.3 \times 10^{-2}$ \\
50 & $6.9 \times 10^{-2}$ & $2.1 \times 10^{0}$ \\
100 & $2.8 \times 10^{-1}$ & $8.3 \times 10^{0}$ \\
500 & $6.9 \times 10^{0}$ & $2.1 \times 10^{2}$ \\
5000 & $6.9 \times 10^{2}$ & $2.1 \times 10^{4}$ \\
50000 & $6.9 \times 10^{4}$ & $4.7 \times 10^{4}$$^\dagger$ \\
\bottomrule
\end{tabular}
\end{minipage}
\hfill
\begin{minipage}{0.45\textwidth}
\centering
\textbf{NOvA-like NB-PD:}\\
Rate and Capacity versus $E_\nu$.\\[0.2cm]
\begin{tabular}{@{}ccc@{}}
\toprule
$E_\nu$ [GeV] & $S$ [s$^{-1}$] & $C$ [bit\;s$^{-1}$] \\
\midrule
2 & $1.0 \times 10^{-4}$ & $2.0 \times 10^{-3}$ \\
10 & $2.5 \times 10^{-3}$ & $5.0 \times 10^{-2}$ \\
50 & $6.3 \times 10^{-2}$ & $1.3 \times 10^{0}$ \\
100 & $2.5 \times 10^{-1}$ & $5.0 \times 10^{0}$ \\
500 & $6.3 \times 10^{0}$ & $1.3 \times 10^{2}$ \\
5000 & $6.3 \times 10^{2}$ & $1.3 \times 10^{4}$ \\
50000 & $6.3 \times 10^{4}$ & $4.6 \times 10^{4}$$^\dagger$ \\
\bottomrule
\end{tabular}
\end{minipage}

\vspace{0.2cm}
\noindent{\scriptsize $^\dagger$At $E_\nu = 50{,}000$~GeV, the $E_\nu^2$ scaling (Eqn~\ref{eq:nbpd_escale}) yields capacities exceeding the theoretical PPM ceiling $C_\text{max} = M\log_2(e)/e \approx 0.53\,M$, because the $S \ll M$ assumption breaks down. Values shown are obtained by numerically maximizing Eqn~\ref{eq:cap_gen} over $P$. For T2K and NOvA, $S/M \approx 0.6$--$0.7$ at this energy, placing them near the saturation ceiling (${\sim}87$--$89\%$ of $C_\text{max}$). }
\end{table}

\begin{table}[H]
\centering
\caption{NB-CM Energy Scaling: detected rate $S$ and PPM capacity $C$ as a function of stored muon energy $E_0$, with all non-energy parameters held fixed at the 150~GeV benchmark values from Table~\ref{tab:master}. The rate scales as $S \propto E_0^4$, yielding a factor of ${\sim}5 \times 10^4$ increase from 10 to 150~GeV.}
\label{tab:factory_scaling}
\begin{tabular}{@{}cccccc@{}}
\toprule
$E_0$ (GeV) & $E_\nu$ (GeV) & $E_{\mu,\text{secondary}}$ (GeV) & $\theta_0$ (deg) & $S$ (s$^{-1}$) & $C$ (bit/s) \\
\midrule
10 & 3.33 & 1.67 & 0.605 & $4.35 \times 10^{-5}$ & $3.9 \times 10^{-3}$ \\
25 & 8.33 & 4.17 & 0.242 & $1.70 \times 10^{-3}$ & $5.9 \times 10^{-2}$ \\
50 & 16.7 & 8.33 & 0.121 & $2.72 \times 10^{-2}$ & $4.6 \times 10^{-1}$ \\
100 & 33.3 & 16.7 & 0.0605 & $4.35 \times 10^{-1}$ & 3.6 \\
150 & 50.0 & 25.0 & 0.0404 & 2.20 & 11.8 \\
\bottomrule
\end{tabular}
\end{table}

\begin{figure}[H]
\centering
\resizebox{\textwidth}{!}{%
\begin{tikzpicture}
\begin{groupplot}[
  group style={group size=2 by 1, horizontal sep=2.9cm},
  width=5.8cm, height=6.9cm,
  xmode=log, ymode=log, xmin=2, xmax=200,
  xlabel={Source energy $E_0$ [GeV]},
  grid=both, grid style={gray!18}, tick align=outside, tickpos=left,
  title style={at={(0.5,1.01)}, anchor=south, font=\small},
  legend style={font=\scriptsize, draw=gray!45, /tikz/every even column/.append style={column sep=8pt}},
  legend cell align=left,
]
\nextgroupplot[ymin=1e-8, ymax=3e1, ylabel={Detected muon rate $S$ [s$^{-1}$]},
  title={(a) Detected muon rate}, legend to name=grouplegend, legend columns=3]
\addplot[gray!60!black, dashed, thick, domain=2:200, samples=2, forget plot] {0.077};
\node[gray!50!black, font=\scriptsize, anchor=south west] at (axis cs:2.2,0.09) {$S_{\mathrm{req}}$ ($C=1$)};
\addplot[draw=none,forget plot,domain=2:200,samples=50,name path=US0]{2.2e-05*(x/7)^2*1.26};
\addplot[draw=none,forget plot,domain=2:200,samples=50,name path=LS0]{2.2e-05*(x/7)^2*0.74};
\addplot[blue!70!black,opacity=0.16,forget plot] fill between[of=US0 and LS0];
\addplot[blue!70!black,thick,domain=2:200]{2.2e-05*(x/7)^2}; \addlegendentry{MINOS}
\addplot[blue!70!black,only marks,mark=*,mark options={fill=white},forget plot,error bars/.cd,y dir=both,y explicit] coordinates {(7,2.2e-05)+-(0,5.72e-06)};
\addplot[draw=none,forget plot,domain=2:200,samples=50,name path=US1]{7e-07*(x/3)^2*1.26};
\addplot[draw=none,forget plot,domain=2:200,samples=50,name path=LS1]{7e-07*(x/3)^2*0.74};
\addplot[red!75!black,opacity=0.16,forget plot] fill between[of=US1 and LS1];
\addplot[red!75!black,thick,domain=2:200]{7e-07*(x/3)^2}; \addlegendentry{K2K}
\addplot[red!75!black,only marks,mark=*,mark options={fill=white},forget plot,error bars/.cd,y dir=both,y explicit] coordinates {(3,7e-07)+-(0,1.82e-07)};
\addplot[draw=none,forget plot,domain=2:200,samples=50,name path=US2]{1e-05*(x/3)^2*1.296};
\addplot[draw=none,forget plot,domain=2:200,samples=50,name path=LS2]{1e-05*(x/3)^2*0.704};
\addplot[green!55!black,opacity=0.16,forget plot] fill between[of=US2 and LS2];
\addplot[green!55!black,thick,domain=2:200]{1e-05*(x/3)^2}; \addlegendentry{T2K}
\addplot[green!55!black,only marks,mark=*,mark options={fill=white},forget plot,error bars/.cd,y dir=both,y explicit] coordinates {(3,1e-05)+-(0,2.96e-06)};
\addplot[draw=none,forget plot,domain=2:200,samples=50,name path=US3]{0.0001*(x/10)^2*1.26};
\addplot[draw=none,forget plot,domain=2:200,samples=50,name path=LS3]{0.0001*(x/10)^2*0.74};
\addplot[orange!90!black,opacity=0.16,forget plot] fill between[of=US3 and LS3];
\addplot[orange!90!black,thick,domain=2:200]{0.0001*(x/10)^2}; \addlegendentry{NOvA}
\addplot[orange!90!black,only marks,mark=*,mark options={fill=white},forget plot,error bars/.cd,y dir=both,y explicit] coordinates {(10,0.0001)+-(0,2.6e-05)};
\addplot[draw=none,forget plot,domain=2:200,samples=50,name path=US4]{0.000356*(x/7)^2*1.26};
\addplot[draw=none,forget plot,domain=2:200,samples=50,name path=LS4]{0.000356*(x/7)^2*0.74};
\addplot[violet,opacity=0.16,forget plot] fill between[of=US4 and LS4];
\addplot[violet,thick,domain=2:200]{0.000356*(x/7)^2}; \addlegendentry{DUNE}
\addplot[violet,only marks,mark=*,mark options={fill=white},forget plot,error bars/.cd,y dir=both,y explicit] coordinates {(7,0.000356)+-(0,9.256e-05)};
\addplot[draw=none,forget plot,domain=10:200,samples=50,name path=USX]{(2.2*(x/150)^4)*1.187};
\addplot[draw=none,forget plot,domain=10:200,samples=50,name path=LSX]{(2.2*(x/150)^4)*0.813};
\addplot[cyan!55!black,opacity=0.20,forget plot] fill between[of=USX and LSX];
\addplot[cyan!55!black,very thick,domain=10:200]{2.2*(x/150)^4}; \addlegendentry{NB-CM}
\addplot[cyan!55!black,only marks,mark=pentagon*,mark size=2.2pt,mark options={draw=black,line width=0.3pt},forget plot,error bars/.cd,y dir=both,y explicit] coordinates {(150,2.2)+-(0,0.4114)};
\nextgroupplot[ymin=1e-7, ymax=3e3, ylabel={PPM channel capacity $C$ [bit/s]},
  title={(b) PPM channel capacity}]
\fill[green!45!black, opacity=0.16] (axis cs:2,1) rectangle (axis cs:200,100);
\draw[green!45!black, dashed, opacity=0.6] (axis cs:2,1)   -- (axis cs:200,1);
\draw[green!45!black, dashed, opacity=0.6] (axis cs:2,100) -- (axis cs:200,100);
\node[green!40!black, font=\scriptsize, anchor=south west] at (axis cs:2.2,1.25) {Feasibility Window};
\addplot[draw=none,forget plot,domain=2:200,samples=50,name path=UC0]{0.000455*(x/7)^2*1.26};
\addplot[draw=none,forget plot,domain=2:200,samples=50,name path=LC0]{0.000455*(x/7)^2*0.74};
\addplot[blue!70!black,opacity=0.16,forget plot] fill between[of=UC0 and LC0];
\addplot[blue!70!black,thick,domain=2:200]{0.000455*(x/7)^2};
\addplot[blue!70!black,only marks,mark=*,mark options={fill=white},forget plot,error bars/.cd,y dir=both,y explicit] coordinates {(7,0.000455)+-(0,0.0001183)};
\addplot[draw=none,forget plot,domain=2:200,samples=50,name path=UC1]{1.83e-05*(x/3)^2*1.26};
\addplot[draw=none,forget plot,domain=2:200,samples=50,name path=LC1]{1.83e-05*(x/3)^2*0.74};
\addplot[red!75!black,opacity=0.16,forget plot] fill between[of=UC1 and LC1];
\addplot[red!75!black,thick,domain=2:200]{1.83e-05*(x/3)^2};
\addplot[red!75!black,only marks,mark=*,mark options={fill=white},forget plot,error bars/.cd,y dir=both,y explicit] coordinates {(3,1.83e-05)+-(0,4.758e-06)};
\addplot[draw=none,forget plot,domain=2:200,samples=50,name path=UC2]{0.000265*(x/3)^2*1.296};
\addplot[draw=none,forget plot,domain=2:200,samples=50,name path=LC2]{0.000265*(x/3)^2*0.704};
\addplot[green!55!black,opacity=0.16,forget plot] fill between[of=UC2 and LC2];
\addplot[green!55!black,thick,domain=2:200]{0.000265*(x/3)^2};
\addplot[green!55!black,only marks,mark=*,mark options={fill=white},forget plot,error bars/.cd,y dir=both,y explicit] coordinates {(3,0.000265)+-(0,7.844e-05)};
\addplot[draw=none,forget plot,domain=2:200,samples=50,name path=UC3]{0.00206*(x/10)^2*1.26};
\addplot[draw=none,forget plot,domain=2:200,samples=50,name path=LC3]{0.00206*(x/10)^2*0.74};
\addplot[orange!90!black,opacity=0.16,forget plot] fill between[of=UC3 and LC3];
\addplot[orange!90!black,thick,domain=2:200]{0.00206*(x/10)^2};
\addplot[orange!90!black,only marks,mark=*,mark options={fill=white},forget plot,error bars/.cd,y dir=both,y explicit] coordinates {(10,0.00206)+-(0,0.0005356)};
\addplot[draw=none,forget plot,domain=2:200,samples=50,name path=UC4]{0.00631*(x/7)^2*1.26};
\addplot[draw=none,forget plot,domain=2:200,samples=50,name path=LC4]{0.00631*(x/7)^2*0.74};
\addplot[violet,opacity=0.16,forget plot] fill between[of=UC4 and LC4];
\addplot[violet,thick,domain=2:200]{0.00631*(x/7)^2};
\addplot[violet,only marks,mark=*,mark options={fill=white},forget plot,error bars/.cd,y dir=both,y explicit] coordinates {(7,0.00631)+-(0,0.0016406)};
\addplot[draw=none,forget plot,domain=10:200,samples=50,name path=UCX]{(6.61*(2.2*(x/150)^4)^0.74)*1.1384};
\addplot[draw=none,forget plot,domain=10:200,samples=50,name path=LCX]{(6.61*(2.2*(x/150)^4)^0.74)*0.8616};
\addplot[cyan!55!black,opacity=0.20,forget plot] fill between[of=UCX and LCX];
\addplot[cyan!55!black,very thick,domain=10:200]{6.61*(2.2*(x/150)^4)^0.74};
\addplot[cyan!55!black,only marks,mark=pentagon*,mark size=2.2pt,mark options={draw=black,line width=0.3pt},forget plot,error bars/.cd,y dir=both,y explicit] coordinates {(150,11.85)+-(0,1.6398)};
\end{groupplot}
\node[anchor=north, yshift=-1.7cm] at ($(group c1r1.south)!0.5!(group c2r1.south)$) {\pgfplotslegendfromname{grouplegend}};
\end{tikzpicture}
}
\caption{Detected muon rate $S$ (left) and PPM channel capacity $C$ (right) versus source energy $E_0$ for the five NB-PD experiments and the NB-CM benchmark. Open circles denote each experiment's nominal operating energy taken from Table~\ref{tab:master}, and the star marks the 150~GeV NB-CM reference point. Shaded bands give the $\pm 1\sigma$ uncertainties. The rate bands are $\pm19\%$ for the NB-CM and $\pm26$ to $30\%$ for the NB-PD sources, a quadrature sum of the pion yield or muon number, the horn focusing or straight-section fraction, and the $\sigma_{CC}$, $R_\mu$, and $A_\text{eff}$ geometry terms, validated against a $10^4$-sample Monte Carlo. The capacity bands follow from the rate bands through the capacity slope, giving $\sigma_C/C = 0.74\,\sigma_S/S$ for the NB-CM ($\pm13.8\%$) and $\sigma_C/C \simeq \sigma_S/S$ for the NB-PD sources. The factor of 10 spanned by the reference $A_\text{eff}$, from present KM3NeT-scale ($10^3$~m$^2$) to next-generation IceCube-Gen2-scale ($10^4$~m$^2$), shifts all curves together and stays far below the $10^3$ to $10^5$ signal rate difference. NB-PD lines apply the $E_\nu^2$ scaling of Eqn~\ref{eq:nbpd_escale}, while the NB-CM line follows the $E_0^4$ law of Eqn~\ref{eq:nbcm_rate} combined with the empirical fit $C = 6.61\,S^{0.74}$~bit/s (Eqn~\ref{eq:huber_fit}). The dashed line in the left panel shows the rate $S_\text{req}$ corresponding to $C = 1$~bit/s, and the shaded green band in the right panel is the $C = 1$--$100$~bit/s feasibility window.}
\label{fig:rate_vs_energy}
\end{figure}
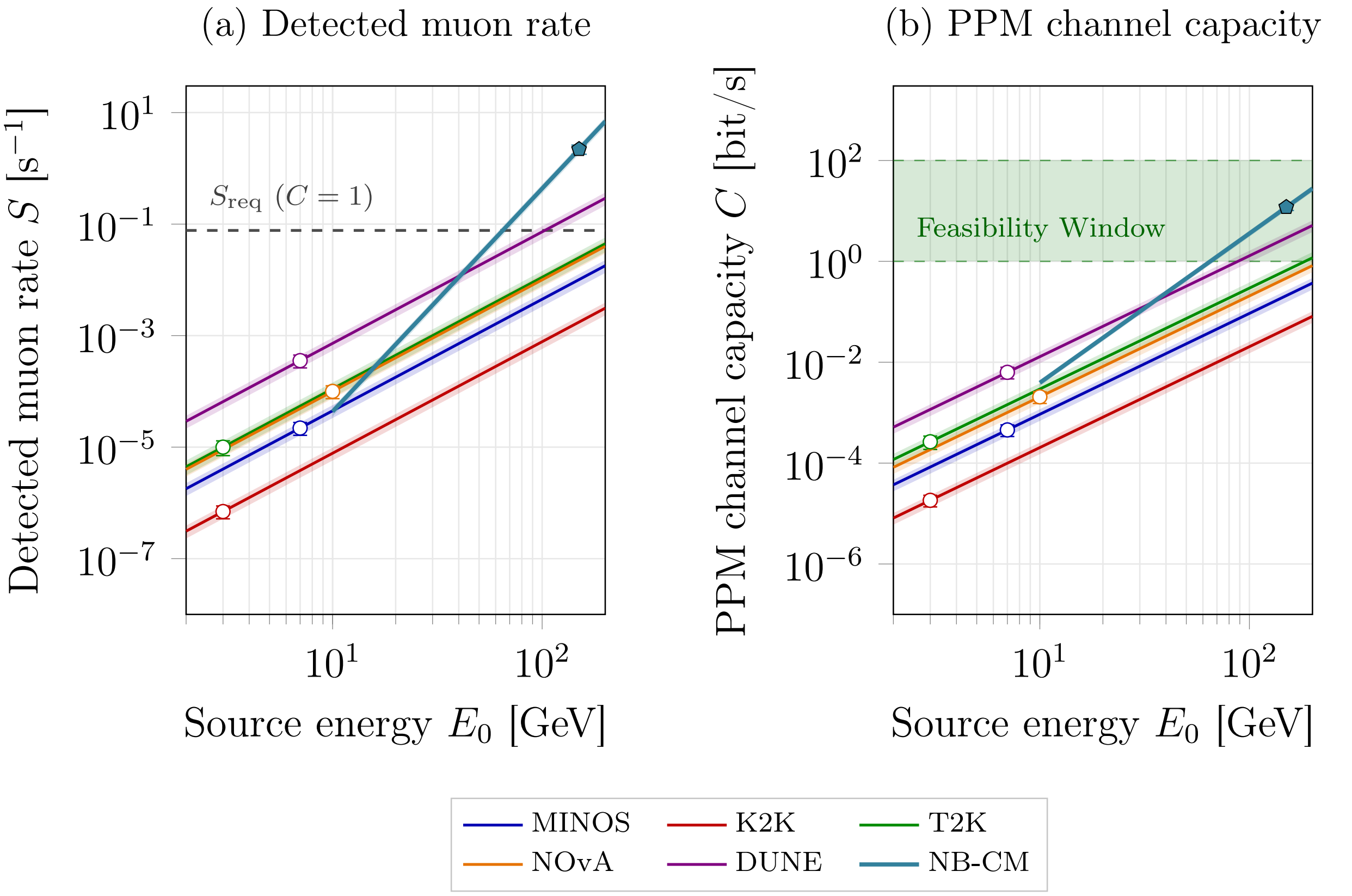

The NB-CM line in Fig.~\ref{fig:rate_vs_energy} has twice the log-log slope of the NB-PD lines and crosses into the feasibility window at $E_0 \approx 60$~GeV, with the 150~GeV benchmark sitting three to five orders of magnitude above the NB-PD facilities at their operating energies. The $\pm 1\sigma$ uncertainty bands are narrow compared with this gap, so neither extrapolation nor uncertainty inflation accounts for it. NB-PD lines only cross the feasibility window at multi-hundred GeV neutrino energies, well beyond any operating or near-future beam, confirming that incremental NB-PD upgrades alone cannot reach feasibility.

At extremely high energies, NB-PD capacities are further limited by PPM saturation as $S$ approaches $M$, beam power escalating to GW regimes, increased false-track backgrounds from TeV-scale hadronic showers, and the short $\mathcal{O}(10^0$--$10^1)$~km baselines of LHC-like beams. Beyond these, a 1~TeV pion beam faces two further constraints at the source, since magnetic-horn focusing and charge selection weaken as $1/p$ with rising momentum, while its pion decay length $\gamma c\tau_\pi \simeq 56$~km at a 1~TeV parent requires a decay region far longer than any existing beam. Table~\ref{tab:pion_scaling} thus represents an idealized scaling comparison: combining TeV-scale beams with long-baseline geometry would exceed the feasibility window, but this does not yet represent a physically realistic design point. The rows above a few hundred GeV are conservative upper bounds on $S$, since $\sigma_{CC}\propto E_\nu$ turns sublinear in the deep-inelastic regime and $R_\mu$ saturates, so both effects would lower the NB-PD entries and further increase the advantage of NB-CM.

The forward neutrino flux now observed at the LHC by FASER and
SND@LHC~\cite{faser2023,snd2023} reaches the TeV energies we extrapolate to above, and FASER's TeV cross section per unit energy matches the linear law of Eqn~\ref{eq:sigma_cc} to within its uncertainty~\cite{faser2024}. However, the geometry is unusable for a link. The flux is fixed to the beam-collision axis, spans the $480$~m to FASER instead of an Earth diameter, and carries no modulation, so its detected rate~\cite{faser2023} falls 4 to 5 orders of magnitude below the NB-CM benchmark. Feasibility requires a directed, steerable, modulable source, not merely a high-energy one.

\FloatBarrier

\section[Conclusions and Future Outlook]{Conclusions and Future Outlook}

The feasibility conclusions of our studies reflect the different regions of parameter space that each examines. In a unified framework, the NB-PD sources scale as $S_{\mathrm{NB\text{-}PD}} \propto N_p E_\nu^2 / L^2$, while NB-CM scales as $S_{\mathrm{NB\text{-}CM}} \propto N_\mu E_0^4 / L^2$ , the latter showing the $\gamma^2$ beaming and storage-ring advantages.

While Huber (2010) treated the NB-CM in isolation, we apply the same rate integral and PPM machinery to five operational or near-future NB-PD experiments (MINOS, K2K, T2K, NOvA, DUNE) and tabulate them alongside the NB-CM such that their feasibility ratios can be read off directly from Tables~\ref{tab:power} and~\ref{tab:master}. The generalized PPM capacity derived in Eqns~\ref{eq:optimality}--\ref{eq:cap_gen} extends Huber's empirical $M = 2^{14}$ fit to arbitrary frame sizes, and the $C \geq 1$~bit/s target is translated into concrete upgrade specifications for each NB-PD facility (Table~\ref{tab:feasibility_req}), with an $E_\nu^2$ scaling extrapolation (Table~\ref{tab:pion_scaling}).

MINOS, K2K, T2K~\cite{t2k}, NOvA~\cite{nova}, DUNE~\cite{dune_tdr}, and Hyper-K~\cite{hyperk} collectively span $S \sim 10^{-7}$--$10^{-4}$~s$^{-1}$ and $C \sim 10^{-5}$--$10^{-3}$~bit/s, three to five orders of magnitude below the NB-CM benchmark that reaches the $C \sim 1$--$100$~bit/s window. Reaching the feasibility window by pure energy scaling would require several-hundred-GeV to multi-TeV neutrinos, at which point PPM frame saturation, GW-class beam power, TeV hadronic backgrounds, and the short $\mathcal{O}(10^{0}$--$10^{1})$~km baselines of LHC-class beams take over. Existing NB-PD designs cannot be upgraded into a viable communication channel, and their energy cost of $E_\text{bit} \sim 10^9$--$10^{10}$~J/bit remains prohibitive.

The NB-CM, by contrast, falls within the feasibility region for realistic parameters. With stored muon energies $E_0 \sim 50$--$150$~GeV, a ${\sim}10^4$~km baseline, and a ${\sim}10^3$~m$^2$ effective area, it reaches $S \sim \mathcal{O}(1)$~s$^{-1}$ and $C \sim 0.5$--$12$~bit/s, at ${\sim}65$~MW wall-plug power and $E_\text{bit} \sim 10^6$--$10^7$~J/bit, $\approx$ 2.5 to 3.5 orders of magnitude better than any NB-PD source. These gains follow directly from the $E_0^4$ scaling and storage-ring geometry. In addition, this analysis applies to one-way transmission only. Two-way links would require an NB-CM-scale source at each end, which is well beyond near-term capability. The $10^3$ to $10^5$ advantage of the NB-CM class is unaffected by the systematic uncertainties, since the rate and capacity of each source carry 1$\sigma$ bands of only 20 to 30\% (Table~\ref{tab:uncertainty_bands}). To reduce these further, it would require a dedicated beam simulation and detector Monte Carlo for a specific facility, which we leave to future work.

Looking ahead, the clearest path to a deployable neutrino communication link runs through NB-CM front ends that reuse the muon production, cooling, and acceleration technology being developed for a future muon collider. A technique developed at the muon science facility of J-PARC~\cite{jparc_muon} also offers an alternative to a muon-collider front end for the NB-CM, having demonstrated a route to cooled muons, but the intensity and energy of the muon beam produced fall far short of the requirements identified in this paper. A dedicated NB-CM with a modestly improved duty cycle, larger detector area, or higher $E_0$ could push capacities into the tens of bits per second across intercontinental and through-Earth baselines. 
On Earth, neutrino communication would become the only known channel capable of carrying information directly through planetary-scale matter without relay infrastructure, a capability no electromagnetic technology can replicate, opening a broad range of strategic applications.

\appendix
\numberwithin{equation}{section}
\section{\texorpdfstring{{Supporting Derivations}}{Supporting Derivations}}

{
\subsection*{The \texorpdfstring{$E_0^4$}{E0^4} rate scaling}
The on-axis $\nu_\mu$ flux from muon decay along a storage-ring straight section (Eqn~\ref{eq:onaxis_flux}) simplifies in the ultra-relativistic limit $E_0\gg m_\mu$, where $\beta\to1$ and $1-\beta\simeq m_\mu^2/2E_0^2$. Writing the scaled energy $x=E_\nu/E_0$, the bracket $3m_\mu^2-4E_0E_\nu(1-\beta)\to m_\mu^2(3-2x)$ and
\begin{equation}
\frac{d\phi}{dE_\nu}\;\simeq\;\frac{N_\mu\,E_0}{\pi\,m_\mu^2\,L^2}\;x^2(3-2x).
\label{eq:app_flux}
\end{equation}
The detected charged-current rate (Eqn~\ref{eq:muon_flux}) weights this flux by the cross section $\sigma_{CC}(E_\nu)=\sigma_0 E_\nu$~\cite{formaggio_zeller} and the secondary-muon range $R_\mu\simeq r\,E_\mu$~\cite{groom} with $E_\mu=(1-\langle y\rangle)E_\nu$, over the effective area $A_\text{eff}$, up to the constant target density $\rho N_A$:
\begin{equation}
S\;=\;A_\text{eff}\int_0^{E_0}\frac{d\phi}{dE_\nu}\,\sigma_{CC}(E_\nu)\,R_\mu\,dE_\nu.
\label{eq:app_rate}
\end{equation}
Substituting $E_\nu=x E_0$ and $dE_\nu=E_0\,dx$, every energy factor scales with $E_0$: the flux prefactor and the measure $dE_\nu$ give $E_0^2$ (the $\gamma^2$ collimation), $\sigma_{CC}\propto E_\nu$ one more power, and $R_\mu\propto E_\mu$ one more, so
\begin{equation}
S\;=\;\frac{\sigma_0\,r\,(1-\langle y\rangle)}{\pi\,m_\mu^2}\,\frac{N_\mu\,A_\text{eff}}{L^2}\,E_0^4\int_0^1 x^4(3-2x)\,dx
\;=\;\frac{4}{15}\,\frac{\sigma_0\,r\,(1-\langle y\rangle)}{\pi\,m_\mu^2}\,\frac{N_\mu\,A_\text{eff}}{L^2}\,E_0^4 ,
\label{eq:app_e04}
\end{equation}
using $\int_0^1 x^4(3-2x)\,dx=\tfrac{3}{5}-\tfrac{1}{3}=\tfrac{4}{15}$. The four powers of $E_0$ are the collimation ($E_0^2$), the cross section ($E_0$), and the muon range ($E_0$), giving $S\propto N_\mu E_0^4/L^2$ as quoted in \S2.4. The NB-PD case replaces the $E_0^2$ boost collimation by the horn-fixed forward-cone fraction $f_\text{horn}$, producing the common $E_\nu^2$ factor from $\sigma_{CC}$ and $R_\mu$, and hence $S\propto N_p E_\nu^2/L^2$.

Evaluating Eqn~\ref{eq:app_e04} with the measured constants gives the absolute normalization from first principles, independently of Huber's benchmark value. With the water target density $\rho N_A = 6.0\times10^{23}$~cm$^{-3}$, the cross-section slope $\sigma_0 = 0.67\times10^{-38}$~cm$^2$\,GeV$^{-1}$~\cite{formaggio_zeller}, the range slope $r = 3.4$~m\,GeV$^{-1}$~\cite{groom}, $\langle y\rangle = 0.5$, $A_\text{eff} = 10^3$~m$^2$, and $L = 10^4$~km, the detected rate at $E_0 = 150$~GeV is
\begin{equation}
\frac{S}{\text{s}^{-1}} \;\simeq\; 2.6\times10^{-14}\,\frac{N_\mu f_\text{straight}}{\text{s}^{-1}},
\label{eq:app_closure}
\end{equation}
with $N_\mu f_\text{straight}$ the muon decay rate into the production straight aimed at the detector. A useful rate $N_\mu f_\text{straight} \simeq 8\times10^{13}$~s$^{-1}$, equivalently ${\sim}2.6\times10^{21}$ decays per year toward the detector at $f_\text{straight} = 0.35$ and of order the IDS-NF design intensity~\cite{ids_nf}, gives $S \simeq 2$~s$^{-1}$. This reproduces Huber's $2.2$~s$^{-1}$ benchmark from the flux integral within the input uncertainties.

\subsection*{Polarization coefficient of the forward rate}
The forward-cone charged-current rate from the decay of a polarized muon is the Michel spectrum~\cite{michel} $x^2[(3-2x)+P_\mu(1-2x)]$ weighted by the cross section $\sigma_{CC}\propto x$, so
\begin{equation}
S(P_\mu)\;\propto\;\int_0^1 x^3\bigl[(3-2x)+P_\mu(1-2x)\bigr]\,dx .
\label{eq:app_michel}
\end{equation}
The unpolarized and polarization-weighted parts are:
\begin{equation}
\int_0^1 x^3(3-2x)\,dx=\tfrac{3}{4}-\tfrac{2}{5}=\tfrac{7}{20},
\qquad
\int_0^1 x^3(1-2x)\,dx=\tfrac{1}{4}-\tfrac{2}{5}=-\tfrac{3}{20},
\label{eq:app_michel_int}
\end{equation}
so that
\begin{equation}
\frac{S(P_\mu)}{S_0}=1+\kappa\,P_\mu,
\qquad
\kappa=\frac{-3/20}{7/20}=-\frac{3}{7}\approx-0.43 .
\label{eq:app_kappa}
\end{equation}
The sign follows from the muon helicity: a spin antiparallel to the momentum ($P_\mu<0$) hardens the forward spectrum and increases the rate, while $P_\mu>0$ softens it.

\subsection*{Pulse detection and erasure probability}
Within a frame, the $S$ detected events are shared among the $P$ transmitted pulses, so each pulse illuminates its slot with a Poisson mean of $S/P$ detected events. The probability that a given pulse yields no event (erased) is:
\begin{equation}
\varepsilon = e^{-S/P},
\qquad
p_d = 1-\varepsilon = 1-e^{-S/P},
\label{eq:app_erasure}
\end{equation}
with $p_d$ the probability that a single pulse is detected, so the binomial weight $\binom{P}{k}\varepsilon^{k}(1-\varepsilon)^{P-k}$ in Eqn~\ref{eq:cap_exact} counts the $k$ erased pulses. The probability that at least one of the $P$ pulses is lost is $1-(1-e^{-S/P})^{P}$.

\subsection*{Pulse-position modulation capacity ceiling}
With perfect detection, each of the $S$ transmitted pulses localizes the symbol among $M/S$ candidate slots~\cite{huber}, giving the ideal information per frame $C_\text{frame}=S\log_2(M/S)$. Maximizing over $S$,
\begin{equation}
\frac{d}{dS}\!\left[S\log_2\frac{M}{S}\right]=\log_2\frac{M}{S}-\log_2 e=0
\;\Longrightarrow\; \frac{M}{S}=e ,
\label{eq:app_ppm_opt}
\end{equation}
so the capacity peaks at $S=M/e$, giving the theoretical ceiling
\begin{equation}
C_\text{max}=\frac{M}{e}\log_2 e=\frac{M\log_2 e}{e}\approx0.53\,M .
\label{eq:app_cmax}
\end{equation}
The capacities in Table~\ref{tab:pion_scaling} approach this ceiling only as $S/M\to 1/e$, in its extreme high-energy rows.
}

\section{\texorpdfstring{{Propagation of Systematic Uncertainties}}{Propagation of Systematic Uncertainties}}

{
The rates and capacities of Tables~\ref{tab:master} and~\ref{tab:feasibility_req} carry systematic uncertainties from the inputs to the rate integral (\S2.4). Treating the independent factors as Gaussian, the fractional rate uncertainty adds in quadrature, $(\sigma_S/S)^2=\sum_x(\sigma_x/x)^2$, over the flux normalization, the cross section $\sigma_{CC}$, the muon range $R_\mu$, and the effective area $A_\text{eff}$. The $1\sigma$ input uncertainties and the quadrature result are listed in Table~\ref{tab:uncertainty}.

\begin{table}[H]
\centering
\caption{Systematic $1\sigma$ input uncertainties for each factor of the rate integral and the resulting quadrature uncertainty on $S$, for the NB-PD and NB-CM source classes.}
\label{tab:uncertainty}
\begin{tabular}{@{}lcc@{}}
\toprule
Source & NB-PD & NB-CM \\
\midrule
Pion yield $n_{\pi/p}$ / stored muons $N_\mu$ & 15\% & 10\% \\
Horn focusing $f_\text{horn}$ / straight fraction $f_\text{straight}$ & 15\% & 5\% \\
Cross section $\sigma_{CC}$ & 5\% (15\% T2K) & 5\% \\
Muon range $R_\mu$ & 10\% & 10\% \\
Effective area $A_\text{eff}$ & 10\% & 10\% \\
\midrule
Quadrature $\sigma_S/S$ & 26\% (30\% T2K) & 19\% \\
\bottomrule
\end{tabular}
\end{table}

The cross-section term widens to 15\% for T2K, whose 0.6~GeV peak lies in the quasi-elastic and $\Delta$-resonance regime~\cite{formaggio_zeller}. For the NB-PD entries $C \propto S\log_2(M/S)$, so
$\sigma_C/C = [1-1/\ln(M/S)]\,\sigma_S/S$, within a few percent of $\sigma_S/S$ at the $M/S$ values here, while the NB-CM benchmark follows Eqn~\ref{eq:huber_fit} carrying $\sigma_C/C = 0.74\,\sigma_S/S$. A $10^4$-sample Monte Carlo that draws each input from its Gaussian reproduces the quadrature bands to $1$--$2\%$ for all six sources. These $\mathcal{O}(20$--$30\%)$ bands are far below the $10^3$--$10^5$ separation between the NB-PD class and the NB-CM benchmark: at its upper $1\sigma$ limit, every NB-PD source remains orders of magnitude below the $1$~bit/s target, while the NB-CM at its lower limit ($C=10.2$~bit/s) is still within the $1$--$100$~bit/s window, so the feasibility conclusion is unchanged.

The resulting central rates and capacities, with their 1$\sigma$ systematic bands, are shown in Table~\ref{tab:uncertainty_bands}.

\begin{table}[H]
\centering
\caption{Central detected rate $S$ and PPM capacity $C$ with 1$\sigma$ systematic bands for the five NB-PD sources and the 150~GeV NB-CM benchmark. The NB-PD capacity bands use $\sigma_C/C \simeq \sigma_S/S$, while the NB-CM band carries the $0.74$ exponent of Eqn~\ref{eq:huber_fit}.}
\label{tab:uncertainty_bands}
\begin{tabular}{@{}lccc@{}}
\toprule
Source & $\sigma_S/S$ & $S \pm 1\sigma$ [s$^{-1}$] & $C \pm 1\sigma$ [bit/s] \\
\midrule
MINOS & 26.0\% & $(2.22 \pm 0.58)\times10^{-5}$ & $(4.55 \pm 1.18)\times10^{-4}$ \\
K2K & 26.0\% & $(6.88 \pm 1.79)\times10^{-7}$ & $(1.83 \pm 0.48)\times10^{-5}$ \\
T2K & 29.6\% & $(1.27 \pm 0.38)\times10^{-5}$ & $(2.65 \pm 0.78)\times10^{-4}$ \\
NOvA & 26.0\% & $(1.09 \pm 0.28)\times10^{-4}$ & $(2.06 \pm 0.54)\times10^{-3}$ \\
DUNE & 26.0\% & $(3.56 \pm 0.93)\times10^{-4}$ & $(6.31 \pm 1.64)\times10^{-3}$ \\
NB-CM (150~GeV) & 18.7\% & $2.20 \pm 0.41$ & $11.85 \pm 1.64$ \\
\bottomrule
\end{tabular}
\end{table}
}

\end{document}